\documentclass[aps,physrev,preprint,11pt,tightenlines,notitlepage,raggedbottom,floatfix,
    superscriptaddress,showkeys,nofootinbib,amsmath,amssymb]{revtex4-2}

\usepackage[T1]{fontenc}
\usepackage{graphicx}
\usepackage{etoolbox}
\usepackage[hidelinks]{hyperref}

\hypersetup{
    pdftitle={Powder-averaged spin-flip SANS from helical magnetic structures},
    pdfauthor={Sivarenjini Shan, Nina-Juliane Steinke, Vladyslav M. Kuchkin,
        Andreas Michels, and Michael P. Adams}
}

\makeatletter
\patchcmd{\frontmatter@abstract@produce}{\penalty-200\relax}{\nobreak}{}{}
\makeatother

\begin{document}

\title{Powder-averaged spin-flip SANS from helical magnetic structures}

\author{Sivarenjini Shan}
\email{shan@ill.fr}
\affiliation{Institut Laue-Langevin, 71~Avenue des Martyrs, 38042~Grenoble, France}
\affiliation{Department of Physics and Materials Science, University of Luxembourg,
    162A~Avenue de la Fa\"{\i}encerie, L-1511~Luxembourg, Grand Duchy of Luxembourg}

\author{Nina-Juliane Steinke}
\affiliation{Institut Laue-Langevin, 71~Avenue des Martyrs, 38042~Grenoble, France}

\author{Vladyslav M.\ Kuchkin}
\affiliation{Department of Physics and Materials Science, University of Luxembourg,
    162A~Avenue de la Fa\"{\i}encerie, L-1511~Luxembourg, Grand Duchy of Luxembourg}

\author{Andreas Michels}
\email{andreas.michels@uni.lu}
\homepage[ORCID: ]{https://orcid.org/0000-0002-2786-295X}
\affiliation{Department of Physics and Materials Science, University of Luxembourg,
    162A~Avenue de la Fa\"{\i}encerie, L-1511~Luxembourg, Grand Duchy of Luxembourg}

\author{Michael P.\ Adams}
\email[Corresponding author: ]{michael.adams@mpsd.mpg.de}
\homepage[ORCID: ]{https://orcid.org/0000-0001-9269-8087}
\affiliation{Max Planck Institute for the Structure and Dynamics of Matter,
    Luruper Chaussee~149, D-22761~Hamburg, Germany}
\affiliation{Center for Free-Electron Laser Science, Notkestra\ss e~85,
    D-22607~Hamburg, Germany}

\date{\today}


\begin{abstract}
Helical magnetic structures are often expected to produce a
Debye--Scherrer-like ring after orientational averaging over the helix
propagation direction. We show that this statement depends on the
polarization channel, by explicitly calculating the powder-averaged spin-flip and unpolarized magnetic SANS cross sections for embedded helices. For helices whose complete
helix frames are isotropically oriented, the unpolarized magnetic SANS
cross section is azimuthally isotropic on the scattering ring. In contrast, the
powder-averaged spin-flip SANS cross section in perpendicular geometry
retains a characteristic angular modulation that is proportional, for a full
orientational average of the helix frame, to $3+\cos 2\theta$. This
modulation is not a failure of the orientational average, but follows directly from
the spin-flip polarization factor. Gaussian and spherical envelopes are used as regularizations
of the ideal infinite helix, allowing the powder average
to be evaluated both analytically and numerically. Motivated by
field-dependent SANS experiments, where an applied magnetic field may restrict the
orientational distribution of helices and eventually drive the system
towards a nearly uniform magnetization state, we also calculate SANS
cross-section maps for a helical model with an additional longitudinal
magnetization component. 
This provides a simple interpolation between a
pure transverse helix and the uniform limit. 
We also discuss a helix embedded in a finite, fixed cube, averaging over helix-frame orientations while keeping the cube unchanged, as relevant for micromagnetic simulations.
The finite cube produces sampling-number-dependent spot patterns that
can mimic incomplete powder averaging. These results provide a compact
reference for interpreting polarized SANS/diffraction data from helical magnetic textures
and for comparing analytical models with finite-volume simulations.
\end{abstract}


\maketitle

\section{Introduction}

Magnetic small-angle neutron scattering (SANS) from helical magnetic states is commonly discussed in reciprocal space in terms of satellite peaks at the magnetic modulation wave vectors. For a single-domain helix, the magnetic scattering is localized around two opposite wave vectors $\pm \mathbf{k}$. For a multidomain or powder-like ensemble with isotropically distributed propagation directions, these satellites are expected to form a Debye--Scherrer ring. This expectation is correct for the location of the intensity in reciprocal space, but it is incomplete if polarization-resolved cross sections are considered. More generally, a complete random orientational average need not produce an isotropic two-dimensional magnetic SANS cross section~\cite{Adams2026SO3Covariant}. This was demonstrated for ensembles of uniformly magnetized Stoner--Wohlfarth particles, for which the remaining angular dependence is determined by the second moments of the magnetization components and the magnetic neutron-scattering projection~\cite{michaeliucrj2023}. For a helix, an additional orientational degree of freedom must be considered: an isotropic distribution of propagation directions is not, by itself, identical to a full orientational average of the helix frame, since the transverse spin basis can still rotate about $\mathbf{k}$~\cite{rmp2019,michelsbook}.

Here we explicitly calculate the spin-flip SANS cross section averaged over all orientations of the helix frame and both chiralities.
In perpendicular geometry, with the incident beam along $\mathbf{e}_x$ and the magnetic guide field along $\mathbf{e}_z$, the powder-averaged spin-flip sum retains a characteristic angular modulation. In the case of a full powder average, this modulation is proportional to
\begin{align}
    3 + \cos2\theta ,
\end{align}
as also follows from the general powder result of
\citet{Adams2026SO3Covariant}.
Here $\theta$ is the detector azimuth measured in the $q_y$--$q_z$~plane. Thus, the perpendicular spin-flip powder pattern is not an intensity-isotropic ring, even for a full isotropic orientational average over the helix frame. By contrast, the unpolarized magnetic SANS cross section, and also the parallel spin-flip geometry for the same model, yield isotropic rings.

The main results of the present work include an analytical expression for the full helix-frame powder average for selected embeddings, which we benchmark by numerical simulations, and the relation of the predicted twofold spin-flip anisotropy to previously reported vortex-like textures~\cite{Adams2024vortex,Adams2026Landscape}.

These findings are practically relevant in several ways. First, they provide a useful check on intuitive interpretations of SANS/diffraction patterns from helical structures: the statement `a powder average gives a ring' must be supplemented by the relevant polarization channel. Second, micromagnetic simulations are necessarily restricted to finite computational volumes, which makes the embedding of a helix in a finite domain practically relevant. Such an embedding weights the helical satellites by the simulation-volume form factor. The resulting finite-volume broadening can produce spectral leakage, side lobes, and spot-like patterns when only a finite number of orientations are averaged~\cite{Harris1978}. Such effects can be mistaken for physical anisotropies unless the finite-size and sampling contributions are separated.
Third, field-dependent SANS experiments do not need to realize a completely isotropic distribution of helix frames. An applied field can introduce a preferred direction in the orientational distribution, and at sufficiently large field the magnetic texture may approach a nearly saturated, spatially uniform state.

Polarized SANS on MnSi has directly revealed a field-induced reorientation of the spin helix and, at higher fields, a transition towards an induced ferromagnetic state~\cite{grigoriev2006}. A related powder experiment is provided by magnetic neutron diffraction from polycrystalline Ho, where the field-dependent magnetic Debye--Scherrer ring of the helical state breaks up into an anisotropic, fan-shaped detector-intensity distribution as the field is increased~\cite{szary2016}. This unpolarized diffraction experiment motivates consideration of field-induced orientational redistribution without uniquely determining the underlying microscopic state, and it does not provide a channel-by-channel comparison with the perpendicular spin-flip calculation below. Moreover, transmission and near-surface SANS measurements on MnSi, together with corresponding forward calculations, show that helical and conical order may produce closely similar finite-$q$ patterns; the additional uniform component of the conical state contributes at $q=0$, where it is normally obscured by the beamstop~\cite{causer2023}. We therefore also consider a phenomenological helical model with an additional longitudinal magnetization component. This model interpolates between a pure transverse helix and the uniform limit and allows us to examine how the characteristic spin-flip anisotropy evolves when the orientational distribution is restricted, following a strategy similar to previous field-dependent vortex and anisotropy-landscape calculations~\cite{Adams2024vortex,Adams2026Landscape}.

We refer to Section~VIII in \citet{rmp2019} for a review of SANS diffraction
from skyrmion lattices and noncollinear spin structures and to the book by
\citet{tapan2006} for a comprehensive summary of neutron diffraction on
magnetic structures.

The article is organized as follows. Section~\ref{sec:model} introduces
the embedded helical state in real and Fourier space, including
Gaussian, spherical, and finite-cube embeddings as different choices of
the same form-factor construction. Section~\ref{sec:sans_cross_sections} introduces the SANS cross sections. Section~\ref{sec:powder_results} establishes the analytical and numerical baseline for the full powder average of transverse helices by comparing the numerically computed powder-averaged
perpendicular spin-flip, parallel spin-flip, and unpolarized SANS cross
sections with the corresponding analytical expressions. Section~\ref{sec:angular_anisotropy}
then applies the same rotation-matrix and SANS formalism to the
field-motivated case of longitudinal helical states with restricted
orientational ensembles. Finally, Section~\ref{sec:conclusions}
summarizes the main findings of this study. The analytical powder averages for the Gaussian and spherical
embeddings are, respectively, given in Appendices~\ref{app:gaussian_average}
and~\ref{app:sphere_average}. Finite-cube effects that are relevant for
micromagnetic simulations and numerical orientational averages are
illustrated in Appendix~\ref{app:cube_effects}.
Appendix~\ref{app:unpolarised} features an angular anisotropy landscape of
longitudinal helical states for the unpolarized magnetic SANS cross section.

\section{Helical magnetization model}
\label{sec:model}

We use the following unitary Fourier-transform convention for the magnetization vector field,
\begin{align}
    \label{eq:mfourierdef1}
    \widetilde{\mathbf{M}}(\mathbf{q}) &= \frac{1}{(2\pi)^{3/2}}\int_{\mathbb{R}^3} \mathbf{M}(\mathbf{r}) \exp(-i\mathbf{q}\cdot\mathbf{r}) d^3r ,
    \\
    \mathbf{M}(\mathbf{r}) &= \frac{1}{(2\pi)^{3/2}}\int_{\mathbb{R}^3} \widetilde{\mathbf{M}}(\mathbf{q}) \exp(+i\mathbf{q}\cdot\mathbf{r}) d^3q .
    \label{eq:mfourierdef2}
\end{align}
Thus, $M_{\mathrm{s}}$ (in A/m) carries the magnetic units, whereas the
dimensionless spatial dependence is specified by the helix basis and the
embedding function below. The helix has a propagation vector of
$\mathbf{k}=k\hat{\mathbf{k}}$ and is embedded in real space by a support
or shape function $S(\mathbf{r})$,~\footnote{Note that this magnetization model fulfills exactly the normalization $|\mathbf{M}(\mathbf{r})| = M_{\mathrm{s}}$ for the spherical embedding~\eqref{eq:SphericalEmbedding} and the cube embedding~\eqref{eq:CubicEmbedding}, but not for the Gaussian embedding~\eqref{eq:GaussianEmbedding}.}
\begin{align}
    \mathbf{M}(\mathbf{r})
    &=
    M_{\mathrm{s}}\mathbf{u}_{\mathrm{c}} \, S(\mathbf{r}) \cos(\mathbf{k} \cdot \mathbf{r}) +
    M_{\mathrm{s}}\mathbf{u}_{\mathrm{s}} \, S(\mathbf{r}) \sin(\mathbf{k} \cdot \mathbf{r}) ,
    \label{eq:helix_real}
\end{align}
where $\mathbf{u}_{\mathrm{c}}$ and $\mathbf{u}_{\mathrm{s}}$ are constant transverse basis
vectors. The corresponding Fourier transform is
\begin{align}
    \widetilde{\mathbf{M}}(\mathbf{q})
    &=
    \frac{M_{\mathrm{s}}\mathbf{u}_{\mathrm{c}}}{2}
    \left[
        \widetilde{S}(\mathbf{q}-\mathbf{k})
        +
        \widetilde{S}(\mathbf{q}+\mathbf{k})
    \right] +
    \frac{M_{\mathrm{s}}\mathbf{u}_{\mathrm{s}}}{2i}
    \left[
        \widetilde{S}(\mathbf{q}-\mathbf{k})
        -
        \widetilde{S}(\mathbf{q}+\mathbf{k})
    \right] .
    \label{eq:embedded_helix_ft}
    \end{align}
Equation~\eqref{eq:helix_real} describes a circular transverse helix
whose local amplitude is set by the embedding function $S(\mathbf r)$.
For the spherical and cubic embeddings, the magnetization amplitude is
constant inside the finite magnetic volume and zero outside. For the
Gaussian embedding, $S$ is a smooth envelope and the same helical texture
is gradually suppressed away from the origin. In all cases,
$\mathbf{u}_{\mathrm{c}}$ and $\mathbf{u}_{\mathrm{s}}$ must be
orthonormal and perpendicular to $\mathbf{k}$. A convenient way to
enforce these conditions is to rotate
the Cartesian basis
$\{\mathbf{e}_x,\mathbf{e}_y,\mathbf{e}_z\}$ by the Euler matrix
$\mathbf{R}(\alpha,\beta,\gamma)
=\mathbf{R}_z(\alpha)\mathbf{R}_y(\beta)\mathbf{R}_z(\gamma)$:~\footnote{
    This construction satisfies the orthogonality conditions $\mathbf{k}\cdot\mathbf{u}_{\mathrm{s}}=0$,
    $\mathbf{k}\cdot\mathbf{u}_{\mathrm{c}}=0$, and
    $\mathbf{u}_{\mathrm{s}}\cdot\mathbf{u}_{\mathrm{c}}=0$, and the norm conditions
    $|\mathbf{u}_{\mathrm{c}}|= 1$,
    $|\mathbf{u}_{\mathrm{s}}|= 1$.}
\begin{align}
    \hat{\mathbf{k}} &= \mathbf{R} \mathbf{e}_z,
    &
    \mathbf{u}_{\mathrm{c}} &= \mathbf{R} \mathbf{e}_y,
    &
    \mathbf{u}_{\mathrm{s}} &= \chi \mathbf{R} \mathbf{e}_x .
\end{align}
Here, $\alpha$ and $\beta$ are the azimuthal and polar angles of
$\hat{\mathbf{k}}$, respectively. The angle $\gamma$ rotates the
transverse pair $\mathbf{u}_{\mathrm{c}}, \mathbf{u}_{\mathrm{s}}$ about $\hat{\mathbf{k}}$, i.e., it defines the phase of the helix, and $\chi=\pm1$ selects the handedness of the helix.

We use three embeddings. The first is a Gaussian envelope with standard 
deviation parameter $\sigma$ and volume $V_{\mathrm{G}}=(2\pi)^{3/2}\sigma^3$ (see below),
\begin{align}
    S_{\mathrm{G}}(\mathbf{r})
    &=
    \exp\left(-\frac{|\mathbf{r}|^2}{2\sigma^2}\right) ,
    \label{eq:GaussianEmbedding}
    \\
    \widetilde{S}_{\mathrm{G}}(\mathbf{q}) &= \sigma^3
    \exp\left(-\frac{\sigma^2|\mathbf{q}|^2}{2}\right) ,
\end{align}
which gives the analytical line shape used below. This Gaussian is not normalized as a probability density. Instead, it is a dimensionless embedding function with $S_{\mathrm{G}}(\mathbf{0})=1$, analogous to the indicator functions used for the sphere and cube below. This choice keeps the central magnetization amplitude equal to $M_{\mathrm{s}}$ and lets the effective magnetic volume be given by the integral $V_{\mathrm{G}}=\int S_{\mathrm{G}}(\mathbf{r})d^3r=(2\pi)^{3/2}\sigma^3$. Using a probability-density normalization would keep this integral equal to unity for all $\sigma$, which would change the magnetization amplitude at $\mathbf r=\mathbf 0$, and would prevent matching $\widetilde{S}_{\mathrm{G}}(\mathbf{0})$ to the zero-wave-vector volume scaling of the finite sphere and cube. In Fourier space, the two helical satellites are weighted by $\widetilde{S}_{\mathrm{G}}(\mathbf{q}\pm\mathbf{k})$.

The second embedding is a finite sphere of radius $R$ and volume $V_{\mathrm{S}}=\frac{4\pi R^3}{3}$,
\begin{align}
    S_{\mathrm{S}}(\mathbf{r})
    &=
    \begin{cases}
    1,& |\mathbf{r}|\le R,\\
    0,& \mathrm{otherwise},
    \end{cases}
    \label{eq:SphericalEmbedding}
    \\
    \widetilde{S}_{\mathrm{S}}(q)
    &=
    \frac{V_{\mathrm{S}}}{(2\pi)^{3/2}}
    s(qR),
    \qquad
    s(x)=3\,\frac{j_1(x)}{x} ,
    \label{eq:sphere_form_factor_main}
\end{align}
where $j_1(x)$ denotes the spherical Bessel function of first order. The spherical embedding is finite, but its form factor is still rotationally invariant. It therefore provides a useful reference case between the analytically smooth Gaussian envelope and the axis-dependent simulation box.

The third embedding is a finite, axis-aligned cube of
half-width $a$ and volume $V_{\mathrm{C}}=(2a)^3$,
\begin{align}
    S_{\mathrm{C}}(\mathbf{r})&=
    \begin{cases}
    1,& \mathbf{r}\in[-a,a]^3,\\
    0,& \mathrm{otherwise},
    \end{cases}
    \label{eq:CubicEmbedding}
    \\
    \widetilde{S}_{\mathrm{C}}(\mathbf{q})
    &=
    \frac{V_{\mathrm{C}}}{(2\pi)^{3/2}}
    \prod_{j=x,y,z}
    \frac{\sin(q_j a)}{q_j a} ,
    \label{eq:cube_form_factor}
\end{align}
whose Fourier transform is the product of sinc functions. Thus, all
embeddings considered below enter through the same mechanism: the
Fourier transform of the embedding function weights the two helical
satellites centered at $\mathbf{q}=\pm\mathbf{k}$.

With the unitary Fourier convention used here,
$\widetilde{S}(\mathbf{0})=(2\pi)^{-3/2}\int S(\mathbf{r})\,d^3r$,
so that $\widetilde{S}_{\mathrm{G}}(0)=V_{\mathrm{G}}/(2\pi)^{3/2}=\sigma^3$, 
$\widetilde{S}_{\mathrm{S}}(0)=V_{\mathrm{S}}/(2\pi)^{3/2}$
and $\widetilde{S}_{\mathrm{C}}(0)=V_{\mathrm{C}}/(2\pi)^{3/2}$, respectively.
For all three embeddings, the zero-wave-vector
limit is the support volume, or effective support volume for the
Gaussian, multiplied by the Fourier normalization factor.
This is the volume scaling that enters the
dimensional scattering amplitudes through
equation~\eqref{eq:embedded_helix_ft}.

\section{SANS cross sections}
\label{sec:sans_cross_sections}

\begin{figure}
    \centering
    \includegraphics[width=0.70\textwidth]{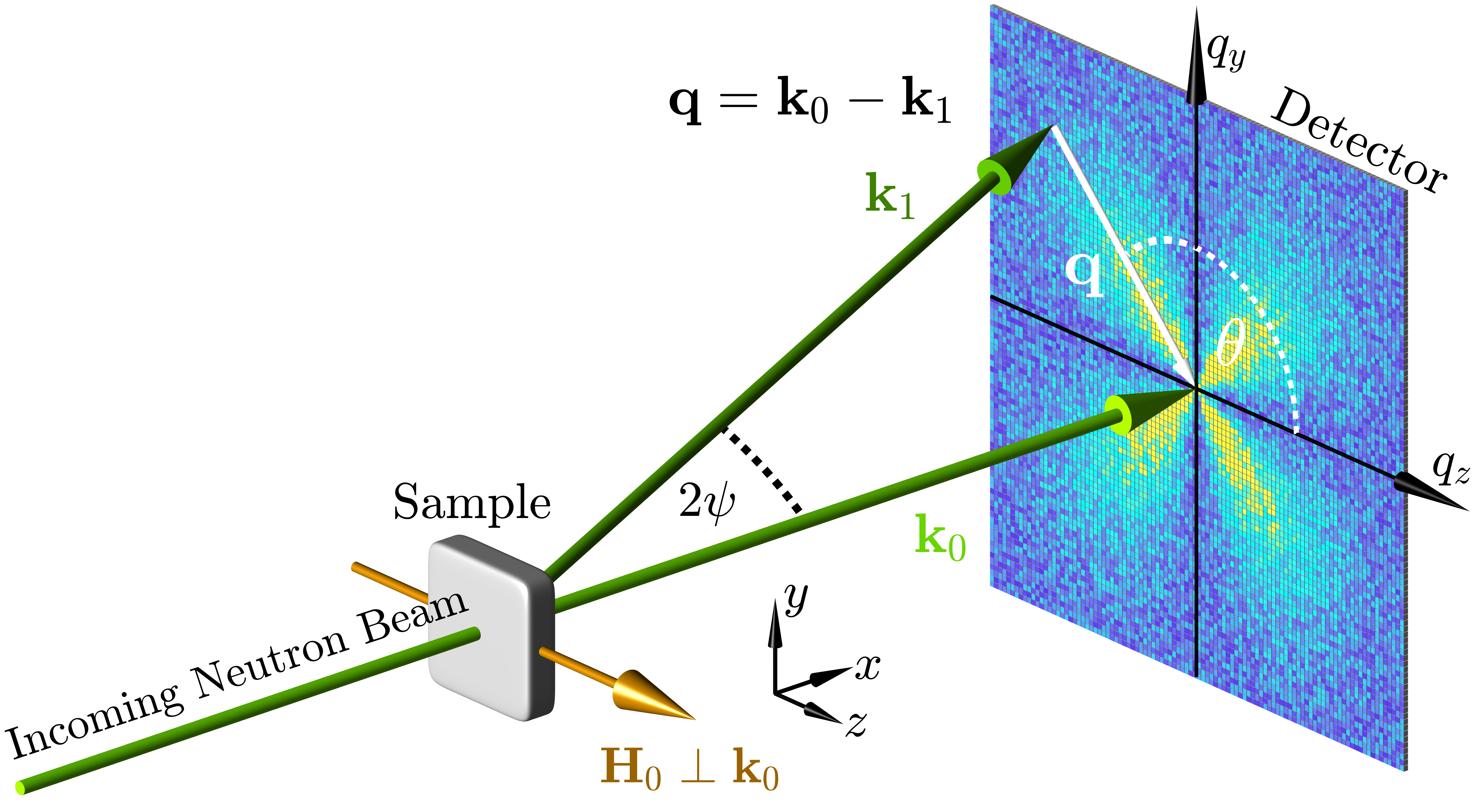}
    \caption{
    SANS geometry used throughout this paper. The incident neutron beam with
    wave vector $\mathbf{k}_0$ is parallel to $\mathbf{e}_x$, and the
    two-dimensional detector records scattering vectors
    $\mathbf{q} = \mathbf{k}_0 - \mathbf{k}_1$ in the $q_y$--$q_z$~plane,
    where $\mathbf{k}_1$ denotes the wave vector of the scattered neutrons. The detector
    azimuth $\theta$ is measured in this plane. The perpendicular spin-flip geometry
    corresponds to a neutron polarization along $\mathbf{H}_0 \parallel \mathbf{e}_z$ (shown here), while
    the parallel spin-flip geometry uses a polarization along $\mathbf{H}_0 \parallel \mathbf{e}_x$. The neutron optical elements (polarizer, spin flipper, analyzer) that are required to measure the spin-flip SANS cross section are not drawn.
    }
    \label{fig1}
\end{figure}

We use the standard SANS geometry shown in Fig.~\ref{fig1}. The incident
neutron beam is along $\mathbf{e}_x$, so that the detector plane is spanned by
$\mathbf{e}_y$ and $\mathbf{e}_z$. A point on the detector is described by
$\mathbf{q}=(0,q_y,q_z)$, where $\hat{\mathbf{q}}=\mathbf{q}/|\mathbf{q}| = \{ 0, \sin\theta, \cos\theta \}$
denotes the unit scattering vector. The angle $\theta$ denotes the detector azimuth
in the $q_y$--$q_z$~plane. In perpendicular
geometry, the neutron polarization or guide field $\mathbf{H}_0$ is along
$\mathbf{e}_z$, whereas in parallel geometry it is along the beam
direction $\mathbf{e}_x$.

In a uniaxial polarization-analysis experiment~\cite{michels2010epjb,kryckaprl2014,zakutna2020,ukleev2024},
the purely magnetic scattering is
resolved into the two spin-flip cross sections
$d\Sigma^{+-}/d\Omega$ and
$d\Sigma^{-+}/d\Omega$,
corresponding to neutron-spin reversal during the scattering process.
Their average defines the polarization-independent spin-flip cross section,
\begin{equation}
\label{eq:sfsum}
\frac{d\Sigma_{\mathrm{sf}}}{d\Omega}
=
\frac12
\left(
\frac{d\Sigma^{+-}}{d\Omega}
+
\frac{d\Sigma^{-+}}{d\Omega}
\right),
\end{equation}

whereas their difference is proportional to the chiral scattering function

\begin{equation}
-iK \mathcal{X}(\mathbf q)
=
\frac12
\left(
\frac{d\Sigma^{+-}}{d\Omega}
-
\frac{d\Sigma^{-+}}{d\Omega}
\right) .
\end{equation}

The constant $K=8\pi^3 V^{-1} b_{\mathrm{H}}^2$ includes the scattering volume $V$ and the magnetic scattering length in the small-angle regime is denoted by $b_{\mathrm{H}} = 2.91 \times 10^8 \, \mathrm{A}^{-1}\mathrm{m}^{-1}$ (the atomic magnetic form factor is approximated by $1$, since we are dealing with forward scattering).

Since the present work is concerned with the orientational powder
average of helical magnetic structures rather than chiral asymmetries,
we consider only the spin-flip sum (equation~(\ref{eq:sfsum})), for which the asymmetric chiral contribution
cancels identically. The resulting spin-flip cross section is an even
function of the scattering vector,

\begin{equation}
\frac{d\Sigma_{\mathrm{sf}}}{d\Omega}(\mathbf q)
=
\frac{d\Sigma_{\mathrm{sf}}}{d\Omega}(-\mathbf q).
\end{equation}

The spin-flip SANS cross sections for the perpendicular ($\perp$) and parallel ($\parallel$) scattering geometries read~\cite{rmp2019,michelsbook}:
\begin{eqnarray}
\label{eq:perp_spinflip}
\frac{d \Sigma^{\perp}_{\mathrm{sf}}}{d \Omega} &=& K \left( |\widetilde{M}_x|^2 + |\widetilde{M}_y|^2 \cos^4\theta + |\widetilde{M}_z|^2 \sin^2\theta \cos^2\theta \right. \\ &&\left. - (\widetilde{M}_y \widetilde{M}_z^{\ast} + \widetilde{M}_y^{\ast} \widetilde{M}_z) \sin\theta \cos^3\theta \right) , \nonumber \\
\label{eq:equation1para}
\frac{d \Sigma^{\parallel}_{\mathrm{sf}}}{d \Omega} &=& K \left( |\widetilde{M}_y|^2 \cos^2\theta + |\widetilde{M}_z|^2 \sin^2\theta \right. \\ &&\left. - (\widetilde{M}_y \widetilde{M}_z^{\ast} + \widetilde{M}_y^{\ast} \widetilde{M}_z) \sin\theta \cos\theta \right) \nonumber ,
\end{eqnarray}
where `$*$' denotes complex conjugation. Unless stated otherwise, the
transverse-helix baseline and its full powder
averages are evaluated without a sample-changing applied field. The
field $\mathbf{H}_0$ that is used to specify the scattering
geometry ($\mathbf{H}_0 \perp \mathbf{k}_0$ or
$\mathbf{H}_0 \parallel \mathbf{k}_0$) refers to the magnetic guide
field at the position of the sample. This field is on the order of a few
mT and its purpose is to maintain the neutron polarization between the
polarizer, sample, and analyzer; its effect on the helical spin
structures is assumed to be negligible. The longitudinal magnetization component 
introduced in Section~\ref{sec:angular_anisotropy} is instead a
field-motivated phenomenological model and is not calibrated to an
applied field strength.

With this in mind, we also display results for the unpolarized magnetic
SANS cross section $d \Sigma_{\mathrm{M}} / d \Omega$, ignoring the
nuclear (structural) scattering. The superscript $\perp$ in the
following expression labels the detector geometry used here, not a
spin-flip channel. The corresponding magnetic SANS cross section is
\begin{eqnarray}
\label{eq:perp_spinflipunpol}
\frac{d \Sigma^{\perp}_{\mathrm{M}}}{d \Omega} &=& K \left( |\widetilde{M}_x|^2 + |\widetilde{M}_y|^2 \cos^2\theta + |\widetilde{M}_z|^2 \sin^2\theta \right. \\ &&\left. - (\widetilde{M}_y \widetilde{M}_z^{\ast} + \widetilde{M}_y^{\ast} \widetilde{M}_z) \sin\theta \cos\theta \right) . \nonumber
\end{eqnarray}
The unitary Fourier transform of the magnetization has units of $\mathrm{A m^2}$ (compare equations~\eqref{eq:mfourierdef1} and \eqref{eq:mfourierdef2}). With $b_{\mathrm{H}} = 2.91 \times 10^8 \, \mathrm{A^{-1}m^{-1}}$
and normalization volume $V$, the differential SANS cross section per sample volume has units
of inverse length. For the Gaussian, sphere, and cube embeddings, we use
$V=V_{\mathrm{G, S, C}}$, respectively (see Section~\ref{sec:model}).
For the Gaussian envelope, $V_{\mathrm{G}}$ is an effective normalization
volume defined by $\int S_{\mathrm{G}}(\mathbf r)d^3r$. Dimensional cross
sections require all lengths entering $\widetilde{\mathbf M}$ and $V$ to
be expressed in SI units; this common conversion does not affect the
normalized figures shown below.

The full orientational powder average is written as an average over all three Euler angles ($\alpha, \beta, \gamma$) and the 
chirality $\chi$, which distinguishes between counterclockwise (CCW) and clockwise (CW) helical states:
\begin{align}
    \left\langle
        \frac{d\Sigma}{d\Omega}
    \right\rangle(\mathbf{q})
    =
    \frac{1}{16\pi^2}
    \sum_{\chi\in\{-1, 1\}}
    \int_{0}^{2\pi}
    \int_{0}^{\pi}
    \int_{0}^{2\pi}
    \frac{d\Sigma}{d\Omega}
    (\mathbf{q};\alpha,\beta,\gamma,\chi)
    \sin\beta\,d\gamma\,d\beta\,d\alpha .
    \label{eq:full_powder_average}
\end{align}
The angle $\gamma$ rotates the transverse helix basis about
$\hat{\mathbf{k}}$. Including this angle is important: it averages over
the helix phase and removes terms that would otherwise depend on an
arbitrary choice of transverse basis. In special cases, additional
symmetries can make this third angular average redundant; examples are
axially symmetric linear-vortex models, for which a fixed transverse
basis can already represent the complete powder result
\cite{Adams2024vortex,Adams2026NuMagSANS}. However, for an arbitrary magnetic
texture, this symmetry reduction is not generally valid.

\subsection{Gaussian-embedded powder average}

The analytical Gaussian powder averages can be written with their physical prefactor as (see Appendix~\ref{app:gaussian_average} for details)
\begin{align}
 \label{eq:gaussian_powder_cross_sections1}
    \left\langle\frac{d\Sigma_{\mathrm{M}}}{d\Omega}\right\rangle
    &=
    \frac{8\pi^3}{V}
    b_{\mathrm{H}}^2M_{\mathrm{s}}^2
    \frac{\sigma^6}{2}
    \mathcal{F}_{\mathrm{G}}(q\sigma,k\sigma),
    \\
    \left\langle\frac{d\Sigma_{\mathrm{sf}}^{\parallel}}{d\Omega}\right\rangle
    &=
    \frac{8\pi^3}{V}
    b_{\mathrm{H}}^2M_{\mathrm{s}}^2
    \frac{\sigma^6}{4}
    \mathcal{F}_{\mathrm{G}}(q\sigma,k\sigma),
    \\
    \left\langle\frac{d\Sigma_{\mathrm{sf}}^{\perp}}{d\Omega}\right\rangle
    &=
    \frac{8\pi^3}{V}
    b_{\mathrm{H}}^2M_{\mathrm{s}}^2
    \frac{\sigma^6}{8}
    \mathcal{F}_{\mathrm{G}}(q\sigma,k\sigma)
    \left(
        3+\cos2\theta
    \right).
    \label{eq:gaussian_powder_cross_sections}
\end{align}

We note that the angular dependences, namely $\theta$ independence and the $3+\cos 2\theta$ modulation, follow from the general powder-averaged SANS expressions of~\citet{Adams2026SO3Covariant} and therefore are not a unique signature of helices.
The dimensionless Gaussian line-shape function $\mathcal{F}_{\mathrm{G}}(q\sigma,k\sigma)$ combines the
satellite envelope and the remaining orientational integral ($u=q\sigma$, $u_0=k\sigma$),
\begin{align}
    \mathcal{F}_{\mathrm{G}}(u,u_0)
    &=
    \exp\left[-(u^2+u_0^2)\right]
    \mathcal{J}(2uu_0),
    \\
    \mathcal{J}(\upsilon) &= 
    \frac{2\sinh\upsilon}{\upsilon}
    -
    \frac{2\cosh\upsilon}{\upsilon^2}
    +
    \frac{2\sinh\upsilon}{\upsilon^3}.
    \label{eq:gaussian_radial_functions}
\end{align}
Equations~\eqref{eq:gaussian_powder_cross_sections1}$-$\eqref{eq:gaussian_powder_cross_sections}
show that the unpolarized and parallel spin-flip channels are isotropic after the full
powder average. The perpendicular spin-flip channel retains the angular
polarization factor $3+\cos2\theta$. Apart from this factor, all three
channels share the same radial dependence and differ only by constant
prefactors.

In the notation of~\citet{Adams2026SO3Covariant}, the
Gaussian tensor derived in Appendix~\ref{app:gaussian_average}
has the correlation spectra transverse and longitudinal to
$\mathbf q$,
\begin{align}
\Gamma_{\perp}(q)
&=\frac{M_{\mathrm{s}}^2\sigma^6}{4}
\mathcal{F}_{\mathrm{G}}(q\sigma,k\sigma),
\nonumber\\
\Gamma_{\parallel}(q)
&=M_{\mathrm{s}}^2\sigma^6
e^{-\sigma^2(q^2+k^2)}
\frac{\upsilon\cosh\upsilon-\sinh\upsilon}{\upsilon^3},
\end{align}
where $\upsilon=2\sigma^2qk$ and the final fraction has
the limit $1/3$ at $\upsilon=0$.
For $q,k>0$, $\Gamma_{\parallel}(q)<\Gamma_{\perp}(q)$.
The averaged magnetic two-point correlation tensor is therefore
not proportional to the identity matrix, despite the
$3+\cos2\theta$ spin-flip modulation. For the equal average over both chiralities, the corresponding
magnetic two-point correlation tensor for $q>0$ is
\begin{align}
\langle\widetilde{\boldsymbol{\Gamma}}\rangle(\mathbf q)
&=\langle\widetilde{\mathbf M}\otimes
\widetilde{\mathbf M}^{\ast}\rangle
\nonumber\\
&=\Gamma_{\perp}(q)
\bigl(\mathbf I_3-\hat{\mathbf q}\otimes\hat{\mathbf q}\bigr)
+\Gamma_{\parallel}(q)
\hat{\mathbf q}\otimes\hat{\mathbf q},
\end{align}
where $\hat{\mathbf q}=\mathbf q/q$, $\mathbf I_3$ is the
identity matrix, and $\otimes$ denotes the dyadic product.
The Halpern--Johnson projection removes the longitudinal term,
so $\Gamma_{\parallel}(q)$ does not enter the magnetic SANS
cross sections.

\subsection{Sphere-embedded powder average}

The spherical embedding provides an analytically tractable finite-volume
counterpart to the Gaussian envelope. Because its form factor depends
only on $|\mathbf{q}|$, the full orientational average can again be
reduced exactly. As shown in Appendix~\ref{app:sphere_average}, the
result has the same channel-dependent angular factors as
Equations~\eqref{eq:gaussian_powder_cross_sections1}$-$\eqref{eq:gaussian_powder_cross_sections},
\begin{align}
    \left\langle
        \frac{d\Sigma_{\mathrm{M}}}{d\Omega}
    \right\rangle
    &=
    \frac{8\pi^3}{V}
    b_{\mathrm{H}}^2M_{\mathrm{s}}^2
    \frac{V_{\mathrm{S}}^2}{(2\pi)^3}
    \frac{\mathcal{F}_{\mathrm{S}}(qR,kR)}{2},
    \\
    \left\langle
        \frac{d\Sigma_{\mathrm{sf}}^{\parallel}}{d\Omega}
    \right\rangle
    &=
    \frac{8\pi^3}{V}
    b_{\mathrm{H}}^2M_{\mathrm{s}}^2
    \frac{V_{\mathrm{S}}^2}{(2\pi)^3}
    \frac{\mathcal{F}_{\mathrm{S}}(qR,kR)}{4},
    \\
    \left\langle
        \frac{d\Sigma_{\mathrm{sf}}^{\perp}}{d\Omega}
    \right\rangle
    &=
    \frac{8\pi^3}{V}
    b_{\mathrm{H}}^2M_{\mathrm{s}}^2
    \frac{V_{\mathrm{S}}^2}{(2\pi)^3}
    \frac{\mathcal{F}_{\mathrm{S}}(qR,kR)}{8}
    \left(
        3+\cos2\theta
    \right),
    \label{eq:sphere_powder_cross_sections_main}
\end{align}
where
\begin{align}
    \mathcal{F}_{\mathrm{S}}(u,u_0)
    =
    \mathcal{K}_0(u,u_0)
    +
    \mathcal{K}_2(u,u_0)
    \label{eq:sphere_lineshape_main}
\end{align}
is the dimensionless spherical line-shape function defined in
Appendix~\ref{app:sphere_average}. Thus, as with the Gaussian embedding, the result is a function of
the dimensionless variables $u=qR$ and $u_0=kR$. For a fixed helix pitch of $L_{\mathrm{D}}=2\pi/k$ and
sphere radius $R$, $kR$ is a parameter and the measured radial dependence
is controlled by $qR$. The spherical support therefore changes the radial
line shape, but not the polarization-induced angular anisotropy. This
makes it a useful control case: it represents a finite simulation volume,
but it does not introduce the preferred Cartesian directions that are
present for a cube. For the cube case, we therefore do not use a compact
analytical powder-average expression, but treat it numerically.

Similarly, in the notation of~\citet{Adams2026SO3Covariant},
the tensor derived in Appendix~\ref{app:sphere_average} for
the spherical embedding has the same form, with correlation spectra
\begin{align}
\Gamma_{\perp}(q)
&=\frac{M_{\mathrm{s}}^2V_{\mathrm{S}}^2}{4(2\pi)^3}
\bigl[\mathcal{K}_0(qR,kR)+\mathcal{K}_2(qR,kR)\bigr],
\nonumber\\
\Gamma_{\parallel}(q)
&=\frac{M_{\mathrm{s}}^2V_{\mathrm{S}}^2}{2(2\pi)^3}
\bigl[\mathcal{K}_0(qR,kR)-\mathcal{K}_2(qR,kR)\bigr].
\end{align}
These spectra generally differ at finite $q$, so here too
the $3+\cos2\theta$ spin-flip modulation does not imply
an averaged magnetic two-point correlation tensor proportional
to the identity matrix.

\section{Results}
\label{sec:results}

\subsection{Full powder average SANS cross sections}
\label{sec:powder_results}

\begin{figure}
    \centering
    \includegraphics[width=0.98\textwidth]{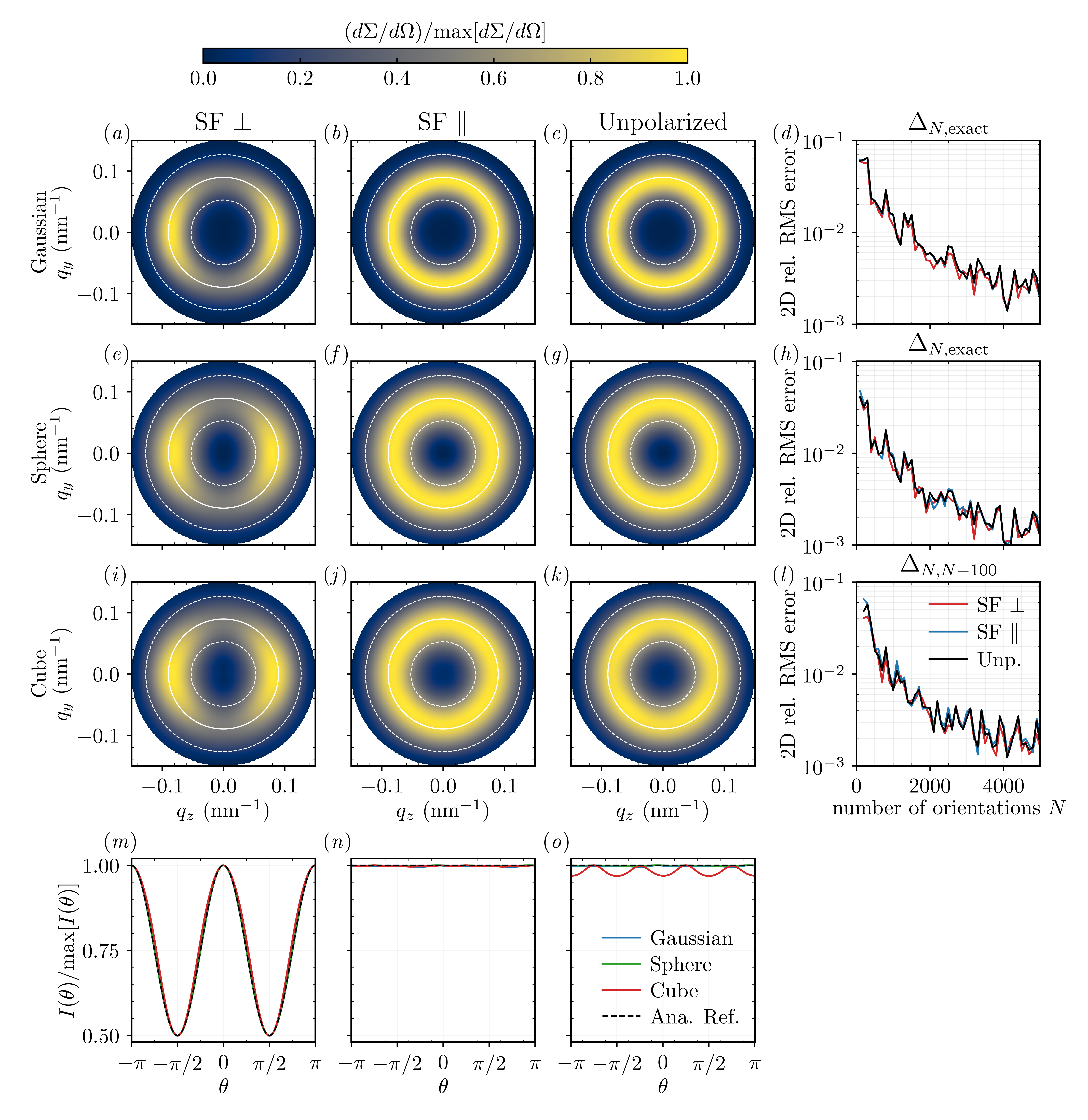}
    \caption{
    Powder-averaged SANS intensities and convergence for Gaussian-,
    sphere-, and cube-embedded helices under the full three-angle
    orientational average. The first three columns show the perpendicular
    spin-flip, parallel spin-flip, and unpolarized magnetic cross sections
    in the detector plane
    $\mathbf{q}=(0,q_y,q_z)$ and inside the circular region
    $|\mathbf{q}|\leq0.15\,\mathrm{nm}^{-1}$, each normalized to its
    maximum. Rows correspond to the three embeddings. The parameters are
    $L_{\mathrm{D}}=70\,\mathrm{nm}$,
    $k=2\pi/L_{\mathrm{D}}\cong0.09\,\mathrm{nm}^{-1}$,
    $R=0.75L_{\mathrm{D}}=52.5\,\mathrm{nm}$, and volume-matched
    Gaussian and cube embeddings with
    $\sigma=0.482L_{\mathrm{D}}=33.76\,\mathrm{nm}$ and
    $2a=1.209L_{\mathrm{D}}=84.63\,\mathrm{nm}$.
    The solid white circle marks $|\mathbf{q}|=k$; the dashed circles
    indicate the annulus
    $q_1\leq q\leq q_2$ used for the radial integration
    (equation~\eqref{eq:radial_average}), with
    $q_1=0.0527\,\mathrm{nm}^{-1}$ and
    $q_2=0.1268\,\mathrm{nm}^{-1}$. The right column shows analytical
    reference errors for the Gaussian and sphere and the stepwise metric
    $\Delta_{N,N-100}$ for the cube. For the cube, the support remains
    detector-aligned while only the helix frame is sampled. The bottom row
    compares $I(\theta)$ with the analytical full-powder reference.
    }
    \label{fig2}
\end{figure}

We compare the analytical powder-averaged SANS cross sections (equations~\eqref{eq:gaussian_powder_cross_sections1}--\eqref{eq:sphere_lineshape_main}) with a numerical quasi-Monte Carlo evaluation of equation~\eqref{eq:full_powder_average} for the Gaussian, spherical, and cubic embeddings described in Section~\ref{sec:model}. This comparison benchmarks the numerical orientational average against known analytical expressions and provides a reference for simulations of more complex structures, for example with the NuMagSANS software package~\cite{Adams2026NuMagSANS}.

The helix propagation direction $\hat{\mathbf{k}}$ is sampled uniformly on the unit sphere and, unless stated otherwise, the transverse angle $\gamma$ is sampled as well. Together, these two averages realize a full isotropic orientational average over the helix frame. The detector plane is $\mathbf{q}=(0,q_y,q_z)$. Since the data in Fig.~\ref{fig2} are normalized to their respective maxima, the common scale factor $b_{\mathrm{H}}^2 M_{\mathrm{s}}^2/V$ is not relevant. In the numerical calculation shown in Fig.~\ref{fig2}, the helix-frame orientations are sampled with a Sobol low-discrepancy sequence~\cite{Virtanen2020SciPy}. The parameters are $N=5000$, $L_{\mathrm{D}}=70\,\mathrm{nm}$ (for FeGe), $k=2\pi/L_{\mathrm{D}}\cong0.09\,\mathrm{nm}^{-1}$, $R=0.75L_{\mathrm{D}}$ for the spherical embedding. The Gaussian width $\sigma$ and the cube half-width $a$ are chosen such that $V_{\mathrm{G}}=V_{\mathrm{S}}=V_{\mathrm{C}}$, giving $\sigma=R[(4\pi/3)/(2\pi)^{3/2}]^{1/3}=0.482L_{\mathrm{D}}$ and $2a=(4\pi R^3/3)^{1/3}=1.209L_{\mathrm{D}}$. This choice equalizes the real-space magnetic volume, but not the detailed reciprocal-space line shape. For the cube, the support remains fixed and axis-aligned in the detector coordinate system while the helix frame is sampled. This corresponds to a finite simulation box, not to a rigid rotation of the cube embedding. For illustration of the angular anisotropy in the SANS cross sections, we define the $q$~averaged SANS cross section $I(\theta)$ evaluated over a finite radial interval enclosing $q\in[q_1, q_2]$ around $q \simeq k$ (white dashed circles in Fig.~\ref{fig2}), where the highest intensities are expected,
\begin{align}
    I(\theta)
    =
    \int_{q_1}^{q_2}
    \left\langle \frac{d\Sigma}{d\Omega}(q,\theta)\right\rangle dq
     .
    \label{eq:radial_average}
\end{align}

Fig.~\ref{fig2} compares the Gaussian, spherical, and cube embeddings for the perpendicular spin-flip, parallel spin-flip, and unpolarized channels. In the bottom row of Fig.~\ref{fig2}, the quantity $I(\theta)/\max[I(\theta)]$ compares the angular shapes of the three embeddings on the same scale. The small residual fourfold modulation of the cube result in Fig.~\ref{fig2}(o) is consistent with the preferred Cartesian directions
of the fixed support. It is absent for the rotationally invariant
Gaussian and spherical embeddings.

A convergence check can be performed by monitoring the relative two-point root-mean-square error measure for the two-dimensional SANS cross section, which we define as
\begin{align}
    \Delta_{X, Y}
    =
    \left[
    \frac{
        \int_{-\pi}^{\pi}
        \int_{0}^{q_{\max}}
        \left[
            \left(\frac{d\Sigma}{d\Omega}\right)_X(q,\theta)
            -
            \left(\frac{d\Sigma}{d\Omega}\right)_Y(q,\theta)
        \right]^2
        q\,dq\,d\theta
    }{
        \int_{-\pi}^{\pi}
        \int_{0}^{q_{\max}}
        \left(\frac{d\Sigma}{d\Omega}\right)_Y^2(q,\theta)
        q\,dq\,d\theta
    }
    \right]^{1/2}.
    \label{eq:convergence_metric2}
\end{align}
Here, the factor $q$ is the Jacobian of the polar detector-plane area
element $dq_y\,dq_z=q\,dq\,d\theta$. This definition is different from
the one-dimensional angular profile $I(\theta)$ in
equation~\eqref{eq:radial_average}, which is used only for the bottom
row of Fig.~\ref{fig2}. In the stepwise analysis, we use
$X=N, Y=N-100$, where the subscript $N$ denotes the orientational
average over $N$ helix-frame orientations. For the comparison with the
analytical reference, we use $X=N$ and $Y= \mathrm{ref}$;
$q_{\max}=0.15\,\mathrm{nm}^{-1}$. Since successive cube averages are
nested, $\Delta_{N,N-100}$ measures the incremental change between two
sampling levels; it is not an absolute error relative to the
infinite-sample result.

\subsection{Angular anisotropy landscape of longitudinal helical states}
\label{sec:angular_anisotropy}

Motivated by field-dependent SANS studies of vortex-like textures
\cite{Adams2024vortex,Adams2026Landscape} and by experimental
observations of field-dependent helical and conical scattering
\cite{grigoriev2006,szary2016,causer2023}, Fig.~\ref{fig3} summarizes
how the perpendicular spin-flip SANS pattern changes when the transverse
helix is mixed with a longitudinal magnetization component and the
orientational distribution is restricted.
The local magnetization $\mathbf{m}'$ is described by a transverse
($x,y$) helix with an additional homogeneous component along the
propagation direction ($z$):
\begin{equation}
\mathbf{m}'(\mathbf{r}')
=
\cos(kz') \, \mathbf{e}_x'
+
\chi \, \sin(kz') \, \mathbf{e}_y'
+
\lambda \, \mathbf{e}_z',
\end{equation}
with the normalized local magnetization
\begin{equation}
\mathbf{M}'(\mathbf{r}')
= M_{\mathrm{s}}
\frac{\mathbf{m}'(\mathbf{r}')}
{\left|\mathbf{m}'(\mathbf{r}')\right|}.
\end{equation}
Here, $k=2\pi/L_{\mathrm{D}}$ determines the helical pitch, $\chi=\pm 1$ is the helix chirality (CCW or CW), and the parameter $\lambda$ controls the longitudinal magnetization component. Increasing $\lambda$ provides a phenomenological proxy for field-induced longitudinal polarization and continuously transforms the transverse helix into a spatially uniform state polarized along its propagation direction.
The global magnetization $\mathbf{M}$ is then defined as the rotation
of the local magnetization $\mathbf{M}'$ by the rotation matrix $\mathbf{R}(\alpha, \beta, \gamma) = \mathbf{R}_z(\alpha) \mathbf{R}_y(\beta) \mathbf{R}_z(\gamma)$:
\begin{align}
    \mathbf{M}(\mathbf{r}) = \mathbf{R} \cdot \mathbf{M}'(\mathbf{R}^T\cdot \mathbf{r}).
\end{align}
The averaged SANS cross section is then defined as:
\begin{align}
    \left\langle
        \frac{d\Sigma}{d\Omega}
    \right\rangle(\mathbf{q};\beta_2)
    =
    \frac{1}{8\pi^2}
    \sum_{\chi\in\{-1, 1\}}
    \int_{0}^{2\pi}
    \int_{0}^{\pi}
    \int_{0}^{2\pi}
    \frac{d\Sigma}{d\Omega}
    (\mathbf{q};\alpha,\beta,\gamma,\chi)\psi_{\beta}(\beta)
    \sin\beta\,d\gamma\,d\beta\,d\alpha ,
    \label{eq:full_powder_average_distribution_dependent}
\end{align}
where $\psi_{\beta}$ restricts an otherwise isotropic solid-angle
distribution to the cone $0\leq\beta\leq\beta_2$:
\begin{align}
    \psi_{\beta}(\beta)
    =
    \frac{\Theta(\beta_2-\beta)}{1-\cos\beta_2},
    \qquad
    0<\beta_2\leq\pi .
\end{align}
This choice is normalized such that
$\int_0^\pi\psi_\beta(\beta)\sin\beta\,d\beta=1$. Thus, for
$\beta_2=\pi$ it corresponds to the full isotropic
orientational average over the helix frame in
equation~\eqref{eq:full_powder_average}. 

The case $\beta_2=0$ in Fig.~\ref{fig3} is defined separately by fixing $\beta=0$,
so that the propagation direction is aligned with $\mathbf e_z$,
while the helix phase remains uniformly averaged.

The map in Fig.~\ref{fig3} was computed with the GPU-accelerated
NuMagSANS software package~\cite{Adams2026NuMagSANS}. It combines 16
magnetic configurations with 16 orientational distributions. The
calculation uses a spherical magnetic volume of radius
$R=20\,\mathrm{nm}$, a lattice spacing of $1\,\mathrm{nm}$, a helical
pitch of $L_{\mathrm D}=20\,\mathrm{nm}$, and $\chi=1$.
The longitudinal parameter is varied over $0\leq\lambda\leq10$, and the
orientational cutoff over $0^\circ\leq\beta_2\leq180^\circ$. Each
orientational average contains 1024 sampled helix frames and includes
the $\alpha$ and $\gamma$ rotations. The integer axis labels
$1,\ldots,16$ index the sampled $\beta_2$ and $\lambda$ values rather
than giving their physical values. Each panel in
Fig.~\ref{fig3} shows the two-dimensional perpendicular spin-flip SANS
cross section $d\Sigma_{\mathrm{sf}}^{\perp}/d\Omega$ normalized to its
maximum value. For the purpose of a compact visual classification, we
adopt the methodology introduced for the angular-anisotropy landscape of
vortex ensembles~\cite{Adams2026Landscape}.
For each calculated two-dimensional spin-flip SANS pattern, the
radially integrated angular intensity
\begin{equation}
I(\theta)
=
\int_{q_{\min}}^{q_{\max}}
\frac{d\Sigma_{\mathrm{sf}}^{\perp}}
{d\Omega}(q,\theta) \, dq
\end{equation}
is evaluated and normalized to its maximum (with ${q_{\min}} = 0.1 \, \mathrm{nm}^{-1}$ and ${q_{\max}} = 0.5 \, \mathrm{nm}^{-1}$). This wider radial interval is used because the longitudinal component and restricted orientational distributions redistribute intensity over a broader part of the detector than the narrow satellite annulus used in Fig.~\ref{fig2}. The resulting profile
is compared by least-squares fitting with the normalized reference functions
\begin{equation}
I(\theta) \sim 1-\cos4\theta,\qquad
I(\theta) \sim 3+\cos2\theta,\qquad
I(\theta) \sim 1 .
\end{equation}

The displayed symmetry class is then assigned according to the smallest
root-mean-square deviation. This classification is intended as a visual
guide to the dominant angular shape, not as a phase diagram. In the
corner notation below, the first and second entries denote the
$\beta_2$ and $\lambda$ indices, respectively. The four
corners of the landscape show the four limiting cases:

\begin{figure}
    \centering
    \includegraphics[width=\linewidth,height=0.80\textheight,keepaspectratio]{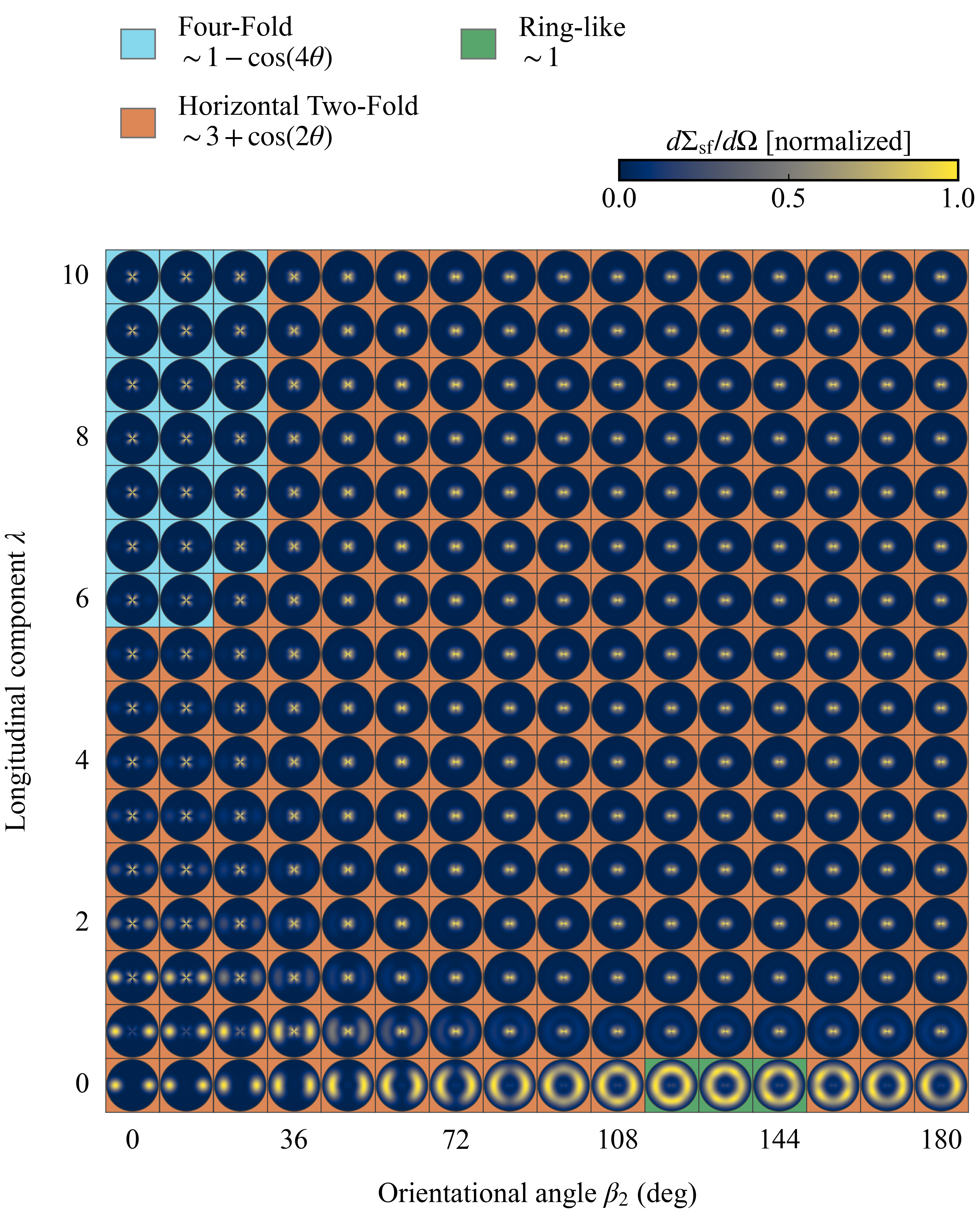}
    \caption{
    Symmetry-resolved map of the normalized two-dimensional perpendicular spin-flip SANS cross section for longitudinal helical states. Columns vary the orientational cutoff $\beta_2$, and rows vary the longitudinal parameter $\lambda$. The background colors identify the reference function with the smallest root-mean-square deviation from the radially integrated angular profile. The horizontal direction corresponds to $q_z$ and the vertical one to $q_y$.
    }
    \label{fig3}
\end{figure}

\noindent
{\textbf{(i)~Coherently oriented transverse helix ($\beta_2 = 0^\circ$ and $\lambda=0$)}}

Due to the finite spatial extent of the coherently oriented
helical state, the ideal magnetic satellites at
$\mathbf{q}=\pm\mathbf{k}$ are broadened by the Fourier transform
of the confining volume. The calculated pattern therefore displays
two Bragg-like intensity maxima associated with the two opposite
helical satellites.

\noindent
{\textbf{(ii)~Coherently oriented, near uniform state ($\beta_2 = 0^\circ$ and $\lambda = 10$)}}

The longitudinal component is sufficiently large that the magnetic configuration is close to a homogeneous (saturated) state polarized along the $z$ direction. Since the orientations remain coherent, the Fourier magnetization is dominated by $\widetilde{M}_z$. In perpendicular spin-flip geometry, the corresponding contribution to the cross section is
\begin{equation}
\frac{d\Sigma_{\mathrm{sf}}^{\perp}}{d\Omega}
\propto
\left|\widetilde{M}_z(q)\right|^2
\sin^2\theta\cos^2\theta.
\end{equation}
Using $\sin^2\theta\cos^2\theta = (1-\cos4\theta)/8$, we obtain the analytically known fourfold angular dependence $I(\theta) \propto 1-\cos4\theta$. Therefore, the fourfold pattern in this corner is the expected perpendicular spin-flip response of a coherently oriented magnetization parallel to $z$.

\noindent
{\textbf{(iii)~Powder-averaged transverse helix ($\beta_2 = 180^\circ$ and $\lambda = 0$)}}

This configuration represents the full orientational
average of the transverse helical state. Isotropic averaging of the
helix-frame orientations distributes the two magnetic satellites
at $\mathbf{q}=\pm\mathbf{k}$ over the spherical shell
$|\mathbf{q}|\simeq k$. This produces a Debye--Scherrer-like ring in the detector plane.

However, the intensity on the ring is not constant in perpendicular
spin-flip geometry. The full orientational average gives:
\begin{equation}
 \label{eq:angular_factor}
\left\langle
\frac{d\Sigma_{\mathrm{sf}}^{\perp}}{d\Omega}
\right\rangle
=
F(q) (3+\cos2\theta),
\end{equation}
where $F(q)$ determines the radial line shape and localizes the
scattering near $q\simeq k$. The factor $3+\cos2\theta$ modulates
the intensity around the ring and produces a twofold angular
anisotropy, as we already discussed in the above sections.

\noindent
{\textbf{(iv)~Powder-averaged, nearly uniform state ($\beta_2 = 180^\circ$ and $\lambda = 10$)}}

This combines the nearly uniform limit
with a full isotropic orientational average over the helix frame. For very large
$\lambda$, the transverse helical components
vanish and the magnetization of each configuration becomes parallel
to its propagation direction,
\begin{equation}
\mathbf{m}(\mathbf r)\rightarrow\widehat{\mathbf k}.
\end{equation}
In the uniform limit $\lambda\to\infty$, the full isotropic
orientational average over the helix frame gives
\begin{equation}
\left\langle |\widetilde M_x|^2\right\rangle
=
\left\langle |\widetilde M_y|^2\right\rangle
=
\left\langle |\widetilde M_z|^2\right\rangle
=
\frac{|\widetilde M|^2}{3},
\end{equation}
while the mixed correlation vanishes,
\begin{equation}
\left\langle
\widetilde M_y\widetilde M_z^*
+
\widetilde M_y^*\widetilde M_z
\right\rangle=0.
\end{equation}
Substitution into the perpendicular spin-flip cross section gives
\begin{align}
\left\langle
\frac{d\Sigma_{\mathrm{sf}}^\perp}
{d\Omega}
\right\rangle
&=
\frac{K|\widetilde M|^2}{3}
\left[
1+\cos^4\theta
+\sin^2\theta\cos^2\theta
\right]
\\
&=
\frac{K|\widetilde M|^2}{6}
\left[3+\cos(2\theta)\right] . \nonumber
\end{align}
Hence, the full powder average of the nearly uniform state belongs
to the horizontal twofold symmetry class.

Appendix~\ref{app:unpolarised} features the analogous case for the unpolarized magnetic SANS cross section $d\Sigma_{\mathrm{M}}^{\perp}/d\Omega$ (equation~(\ref{eq:perp_spinflipunpol})).

\section{Conclusion}
\label{sec:conclusions}

The present work distinguishes three effects that are often conflated in the interpretation of powder-averaged SANS from helical magnetic structures. First, the orientational distribution of the helix propagation direction determines where scattering appears in reciprocal space, with an isotropic distribution of propagation directions producing a ring at $|\mathbf{q}| \simeq k$. Second, the polarization channel controls the angular intensity on this ring. While the unpolarized magnetic cross section and the parallel spin-flip geometry remain isotropic after a full isotropic orientational average over the helix frame, the perpendicular spin-flip geometry exhibits the intrinsic $3+\cos2\theta$ modulation of the ideal transverse helix. Third, rotationally invariant Gaussian and spherical embeddings modify the radial line shape without changing these channel-dependent angular factors. They therefore provide analytical reference cases. By contrast, a fixed axis-aligned cube introduces preferred Cartesian directions in addition to sinc side lobes, and sampling-dependent spot patterns.

These results demonstrate that powder averaging alone does not imply an intensity-isotropic spin-flip SANS ring (Debye--Scherrer ring). The observed anisotropy is an intrinsic consequence of the spin-flip projection rather than a failure of orientational averaging. Moreover, a complete powder average requires averaging over both the helix propagation direction and the rotation of the transverse basis.

The same $3+\cos2\theta$ dependence also occurs for
orientationally averaged linear and hyperbolic vortex textures
\cite{Adams2024vortex,Adams2026Landscape,Adams2026NuMagSANS},
consistent with the general powder-averaged SANS expressions
of~\citet{Adams2026SO3Covariant}.
For the full helix-frame averages with Gaussian and spherical
embeddings, this angular factor is exact.
The helix and embedding parameters determine the $q$-dependent
correlation spectra, which generally satisfy
$\Gamma_{\parallel}(q)\neq\Gamma_{\perp}(q)$.
Thus, the modulation does not require an averaged magnetic
two-point correlation tensor proportional to the identity matrix.

The experimental utility of such symmetry-resolved forward models has
recently been demonstrated by polarized SANS measurements on iron oxide
multicore assemblies. There, field-dependent two-dimensional spin-flip
patterns were compared quantitatively with the linear-vortex model and
were found to be consistent with low-field vortex-type flux-closure
correlations~\cite{rai2026}. Although the real-space texture differs
from the helix considered here, the comparison illustrates how angular
SANS signatures can constrain candidate magnetization states when the
polarization channel and orientational distribution are treated
explicitly.

The analytical expressions presented here therefore provide a compact reference for interpreting polarized diffraction data from helical and vortex-like magnetic textures. They also clarify how intrinsic symmetry-controlled anisotropies can be distinguished from finite-volume and sampling artifacts in numerical SANS simulations.

\begin{acknowledgments}
S.S., N.-J.S., and A.M.\ acknowledge financial support from the Marie
Sk{\l}odowska-Curie \mbox{COFUND} program ``NEXTSTEP'' (Grant No.~101177133).
M.P.A., and A.M.\ acknowledge financial support from
the National Research Fund of Luxembourg (AFR Grant No.~15639149).
V.M.K.\ acknowledges financial support from the European Union's Horizon
Europe research and innovation programme under the Marie Sk{\l}odowska-Curie
grant agreement No.~101203692 (QUANTHOPF).
\end{acknowledgments}

\appendix

\section{Analytical powder average for a Gaussian-embedded helix}
\label{app:gaussian_average}

This appendix gives the analytical calculation underlying
equations~(\ref{eq:gaussian_powder_cross_sections1})--(\ref{eq:gaussian_radial_functions}).
A general tensor formulation of powder-averaged magnetic SANS
is given in~\citet{Adams2026SO3Covariant}.
Here we evaluate the orientational average explicitly to distinguish
the averaging over the propagation direction from that over the
transverse helix phase $\gamma$.
We start from the general Fourier amplitude in
equation~\eqref{eq:embedded_helix_ft} and write the dimensional
magnetization as
\begin{align}
    \widetilde{\mathbf{M}}
    (\mathbf{q};\mathbf{u}_{\mathrm{c}},\mathbf{u}_{\mathrm{s}},\mathbf{k})
    &=
    M_{\mathrm{s}}
    \left[
        A(\mathbf{q},\mathbf{k})\mathbf{u}_{\mathrm{c}}
        +
        B(\mathbf{q},\mathbf{k})\mathbf{u}_{\mathrm{s}}
    \right],
    \label{eq:embedded_helix_ft_appx}
    \\
    A(\mathbf{q},\mathbf{k})
    &=
    \frac{
        \widetilde{S}_{\mathrm{G}}(\mathbf{q}-\mathbf{k})
        +
        \widetilde{S}_{\mathrm{G}}(\mathbf{q}+\mathbf{k})
    }{2},
    \\
    B(\mathbf{q},\mathbf{k})
    &=
    \frac{
        \widetilde{S}_{\mathrm{G}}(\mathbf{q}-\mathbf{k})
        -
        \widetilde{S}_{\mathrm{G}}(\mathbf{q}+\mathbf{k})
    }{2i},
    \\
    \widetilde{S}_{\mathrm{G}}(\mathbf{q})
    &=
    \sigma^3
    \exp\left(
        -\frac{\sigma^2|\mathbf{q}|^2}{2}
    \right).
\end{align}
Since $\widetilde{S}_{\mathrm{G}}$ is real and positive, $A$ is real and $B$ is purely imaginary. 
Hence, all interference terms proportional to $A^\ast B+AB^\ast=2\mathrm{Re}(A^\ast B)$ vanish in the cross sections below. 
We define the vectors $\mathbf{u}_{\mathrm{c}}$, $\mathbf{u}_{\mathrm{s}}$, and $\mathbf{k}$ by 
rotating the Cartesian unit vectors
$\{\mathbf{e}_x,\mathbf{e}_y,\mathbf{e}_z\}$ by the Euler matrix
$\mathbf{R}(\alpha,\beta,\gamma)
=\mathbf{R}_z(\alpha)\mathbf{R}_y(\beta)\mathbf{R}_z(\gamma)$, which satisfies orthonormality:
\begin{align}
    \hat{\mathbf{k}} &= \mathbf{R} \mathbf{e}_z,
    &
    \mathbf{u}_{\mathrm{c}} &= \mathbf{R} \mathbf{e}_y,
    &
    \mathbf{u}_{\mathrm{s}} &= \chi \mathbf{R} \mathbf{e}_x .
    \label{eq:OrtonomalBaseAppxA}
\end{align}
For $\hat{\mathbf{q}}=(0,\sin\theta,\cos\theta)$ and $\mathbf{k}=k\hat{\mathbf{k}}$, we introduce
\begin{align}
    \mu
    &=
    \hat{\mathbf{q}}\cdot\hat{\mathbf{k}},
    \\
    \eta
    &=
    \sigma^2 qk,
    \\
    C(q)
    &=
    \sigma^3
    \exp\left[
        -\frac{\sigma^2}{2}(q^2+k^2)
    \right].
\end{align}
Using these definitions the functions $A$ and $B$ are more simply written as:
\begin{align}
    A(\mathbf{q},\mathbf{k})
    &=
    C(q)\cosh(\eta\mu),
    \\
    B(\mathbf{q},\mathbf{k})
    &=
    -iC(q)\sinh(\eta\mu).
\end{align}
In this reformulation of $A$ and $B$ we use 
the identity $|\mathbf{q}\pm \mathbf{k}|^2 = q^2 + k^2 \pm 2q k (\hat{\mathbf{q}}\cdot\hat{\mathbf{k}})$.
The nonchiral SANS cross sections used in this work contain only the
real symmetric products of the Fourier magnetization components. We
therefore introduce
\begin{align}
    T_{ij}
    =
    \operatorname{Re}
    \left[
        \widetilde{M}_i\widetilde{M}_j^{\ast}
    \right],
    \qquad
    i,j\in\{x,y,z\}.
\end{align}
Since $A$ is real and $B$ is purely imaginary, the mixed terms
proportional to $AB^\ast$ are purely imaginary and do not contribute to
$T_{ij}$. Hence
\begin{align}
    T_{ij}
    =
    M_{\mathrm{s}}^2
    \left[
        |A|^2 u_{\mathrm{c},i}u_{\mathrm{c},j}
        +
        |B|^2 u_{\mathrm{s},i}u_{\mathrm{s},j}
    \right],
\end{align}
with
\begin{align}
    |A|^2
    &=
    C^2(q)\cosh^2(\eta\mu),
    \\
    |B|^2
    &=
    C^2(q)\sinh^2(\eta\mu).
\end{align}
The powder average of the SANS cross section for an equal mixture of both chiralities is then defined as~\footnote{The Jacobian factor $\sin\beta$ follows from the Haar measure on $\mathrm{SO}(3)$ associated with the Euler angles $\alpha$, $\beta$, and $\gamma$.}
\begin{align}
    \left\langle
        \frac{d\Sigma}{d\Omega}
    \right\rangle(\mathbf{q})
    =
    \frac{1}{16\pi^2}
    \sum_{\chi\in\{-1, 1\}}
    \int_{0}^{2\pi}
    \int_{0}^{\pi}
    \int_{0}^{2\pi}
    \frac{d\Sigma}{d\Omega}
    (\mathbf{q};\alpha,\beta,\gamma,\chi)
    \sin\beta\,d\gamma\,d\beta\,d\alpha .
\end{align}
For the nonchiral SANS cross sections considered here, the two
chiralities give identical intensities. Changing $\chi$ to $-\chi$
changes $\mathbf u_{\mathrm{s}}$ to $-\mathbf u_{\mathrm{s}}$, while
$\hat{\mathbf k}$ and $\mathbf u_{\mathrm{c}}$ are unchanged. Since the
interference terms proportional to $A^\ast B+AB^\ast$ vanish, the
remaining cross sections contain $\mathbf u_{\mathrm{s}}$ only through
quadratic products. They are therefore invariant under
$\mathbf u_{\mathrm{s}}\rightarrow-\mathbf u_{\mathrm{s}}$. The sum over
$\chi=\pm1$ can thus be replaced by a factor of two, and one may set
$\chi=1$ without loss of generality:
\begin{align}
    \left\langle
        \frac{d\Sigma}{d\Omega}
    \right\rangle(\mathbf{q})
    =
    \frac{1}{8\pi^2}
    \int_{0}^{2\pi}
    \int_{0}^{\pi}
    \int_{0}^{2\pi}
    \frac{d\Sigma}{d\Omega}
    (\mathbf{q};\alpha,\beta,\gamma)
    \sin\beta\,d\gamma\,d\beta\,d\alpha.
\end{align}
The next step is to perform the $\gamma$ integration. The propagation
direction $\hat{\mathbf{k}}$ is invariant under rotations about itself,
whereas the transverse basis vectors rotate in the plane perpendicular
to $\hat{\mathbf{k}}$. For positive chirality, $\chi=1$, the vectors in
equation~\eqref{eq:OrtonomalBaseAppxA} can be written as
\begin{align}
    \hat{\mathbf{k}}
    &=
    \{
        \cos\alpha\sin\beta,
        \sin\alpha\sin\beta,
        \cos\beta
    \},
    \\
    \mathbf{u}_{\mathrm{c}}'
    &=
    \{
        -\sin\alpha,
        \cos\alpha,
        0
    \},
    \\
    \mathbf{u}_{\mathrm{s}}'
    &=
    \{
        \cos\alpha\cos\beta,
        \sin\alpha\cos\beta,
        -\sin\beta
    \}.
    \label{eq:appendix_new_basis}
    \\
     \mathbf{u}_{\mathrm{c}} 
    &=
    \mathbf{u}_{\mathrm{c}}'\cos\gamma
    -
    \mathbf{u}_{\mathrm{s}}'\sin\gamma,
    \\
    \mathbf{u}_{\mathrm{s}} 
    &=
    \mathbf{u}_{\mathrm{c}}'\sin\gamma
    +
    \mathbf{u}_{\mathrm{s}}'\cos\gamma .
    \label{eq:appendix_gamma_basis}
\end{align}
The magnetic SANS cross sections are linear combinations of the tensor
components $T_{ij}$ with geometry-dependent polarization factors. Since
the $\gamma$ dependence enters only through the transverse basis vectors,
we first average $T_{ij}$ over the transverse-basis angle:
\begin{align}
    \left\langle T_{ij}\right\rangle_{\gamma}
    =
    M_{\mathrm{s}}^2
    \left[
        |A|^2
        \left\langle
            u_{\mathrm{c},i}u_{\mathrm{c},j}
        \right\rangle_{\gamma}
        +
        |B|^2
        \left\langle
            u_{\mathrm{s},i}u_{\mathrm{s},j}
        \right\rangle_{\gamma}
    \right].
\end{align}
The remaining task is the $\gamma$ average of the two transverse
outer-product matrices. Using equation~\eqref{eq:appendix_gamma_basis},
one obtains
\begin{align}
    \left\langle
        u_{\mathrm{c},i}u_{\mathrm{c},j}
    \right\rangle_{\gamma}
    =
    \left\langle
        u_{\mathrm{s},i}u_{\mathrm{s},j}
    \right\rangle_{\gamma}
    =
    \frac{1}{2}
    \left(
        u_{\mathrm{c},i}'u_{\mathrm{c},j}'
        +
        u_{\mathrm{s},i}'u_{\mathrm{s},j}'
    \right).
\end{align}
The primed vectors and $\hat{\mathbf{k}}$ form an orthonormal basis.
Therefore,
\begin{align}
    u_{\mathrm{c},i}'u_{\mathrm{c},j}'
    +
    u_{\mathrm{s},i}'u_{\mathrm{s},j}'
    =
    \delta_{ij}
    -
    \hat{k}_i\hat{k}_j .
\end{align}
Together with
$|A|^2+|B|^2=C^2(q)\cosh(2\eta\mu)$, this gives the
$\gamma$-averaged tensor
\begin{align}
    \left\langle T_{ij}\right\rangle_{\gamma}
    =
    \frac{M_{\mathrm{s}}^2 C^2(q)}{2}
    \cosh(2\eta\mu)
    \left(
        \delta_{ij}
        -
        \hat{k}_i\hat{k}_j
    \right).
    \label{eq:appendix_gamma_averaged_tensor}
\end{align}
The remaining average over $\alpha$ and $\beta$ is an orientational
average over $\hat{\mathbf{k}}$. It is axially symmetric about
$\hat{\mathbf{q}}$ and can be written in terms of
$\upsilon=2\eta$ and the two scalar integrals
\begin{align}
    J_0(\upsilon)
    &=
    \left\langle
        \cosh(\upsilon\mu)
    \right\rangle_{\alpha,\beta}
    =
    \frac{1}{2}\int_{-1}^{1} \cosh(\upsilon\mu) d\mu
    =
    \frac{\sinh\upsilon}{\upsilon},
    \\
    J_2(\upsilon)
    &=
    \left\langle
        \mu^2\cosh(\upsilon\mu)
    \right\rangle_{\alpha,\beta}
    =
    \frac{1}{2}\int_{-1}^{1} \cosh(\upsilon\mu)\mu^2 d\mu
    =
    \frac{\sinh\upsilon}{\upsilon}
    -
    \frac{2\cosh\upsilon}{\upsilon^2}
    +
    \frac{2\sinh\upsilon}{\upsilon^3}.
\end{align}
Here, the brackets denote the normalized orientational average over
$\hat{\mathbf{k}}$. The variable $\mu=\hat{\mathbf{q}}\cdot\hat{\mathbf{k}}$
is the cosine of the angle between the scattering vector and the helix
propagation direction. Since the remaining weight depends only on
$\mu$, the orientational average is axially symmetric about
$\hat{\mathbf{q}}$. Therefore, the second-rank tensor
$\langle\hat{k}_i\hat{k}_j\cosh(\upsilon\mu)\rangle_{\alpha,\beta}$
can only contain the two invariant tensors $\delta_{ij}$ and
$\hat{q}_i\hat{q}_j$. Its coefficients are fixed by taking the trace,
which gives $J_0(\upsilon)$, and by contracting with
$\hat{q}_i\hat{q}_j$, which gives $J_2(\upsilon)$. This yields
\begin{align}
    \left\langle
        \hat{k}_i\hat{k}_j
        \cosh(\upsilon\mu)
    \right\rangle_{\alpha,\beta}
    =
    \frac{J_0(\upsilon)-J_2(\upsilon)}{2}
    \delta_{ij}
    +
    \frac{3J_2(\upsilon)-J_0(\upsilon)}{2}
    \hat{q}_i\hat{q}_j .
\end{align}
Substitution into equation~\eqref{eq:appendix_gamma_averaged_tensor}
yields
\begin{align}
    \left\langle T_{ij}\right\rangle_{\alpha,\beta,\gamma}
    =
    \frac{M_{\mathrm{s}}^2 C^2(q)}{4}
    \left[
        \left(
            J_0+J_2
        \right)
        \delta_{ij}
        +
        \left(
            J_0-3J_2
        \right)
        \hat{q}_i\hat{q}_j
    \right],
    \label{eq:appendix_full_average_tensor}
\end{align}
where the argument $\upsilon$ of $J_0$ and $J_2$ has been suppressed.
With $u=q\sigma$ and $u_0=k\sigma$, the dimensionless Gaussian line-shape
function is
\begin{align}
    \mathcal{F}_{\mathrm{G}}(u,u_0)
    =
    \exp\left[-(u^2+u_0^2)\right]
    \left[
        J_0(2uu_0)+J_2(2uu_0)
    \right].
    \label{eq:appendix_gaussian_lineshape}
\end{align}
The expressions for $J_0$ and $J_2$ are evaluated by their finite
small-argument limits when $\upsilon\rightarrow0$, namely
$J_0(0)=1$ and $J_2(0)=1/3$.
Finally, inserting equation~\eqref{eq:appendix_full_average_tensor} into
the unpolarized, parallel spin-flip, and perpendicular spin-flip SANS
cross sections gives the full Gaussian powder averages
\begin{align}
    \left\langle\frac{d\Sigma_{\mathrm{M}}}{d\Omega}\right\rangle
    &=
    \frac{8\pi^3}{V}
    b_{\mathrm{H}}^2M_{\mathrm{s}}^2
    \frac{\sigma^6}{2}
    \mathcal{F}_{\mathrm{G}}(q\sigma,k\sigma),
    \label{eq:appendix_unpolarized_lead}
    \\
    \left\langle\frac{d\Sigma_{\mathrm{sf}}^{\parallel}}{d\Omega}\right\rangle
    &=
    \frac{8\pi^3}{V}
    b_{\mathrm{H}}^2M_{\mathrm{s}}^2
    \frac{\sigma^6}{4}
    \mathcal{F}_{\mathrm{G}}(q\sigma,k\sigma),
    \label{eq:appendix_parallel_lead}
    \\
    \left\langle\frac{d\Sigma_{\mathrm{sf}}^{\perp}}{d\Omega}\right\rangle
    &=
    \frac{8\pi^3}{V}
    b_{\mathrm{H}}^2M_{\mathrm{s}}^2
    \frac{\sigma^6}{8}
    \mathcal{F}_{\mathrm{G}}(q\sigma,k\sigma)
    \left(
        3+\cos2\theta
    \right).
    \label{eq:appendix_leading_result}
\end{align}
Equations~\eqref{eq:appendix_unpolarized_lead} and
\eqref{eq:appendix_parallel_lead} are independent of the detector
azimuth, whereas equation~\eqref{eq:appendix_leading_result} retains the
characteristic perpendicular spin-flip anisotropy.

The reduction to the transverse tensor in
equation~\eqref{eq:appendix_gamma_averaged_tensor} is exact for the
Gaussian model, not only an asymptotic statement for well-separated
satellites. If the transverse angle is held fixed, for example by
setting $\gamma=0$, additional basis-dependent terms can remain. Those
terms are basis-dependent contributions of an incomplete helix-frame
average and are not part of the full powder result. Thus, a proper powder average over
helices requires sampling both the propagation direction and the
rotation of the transverse helix basis. With this full average, the
unpolarized and parallel spin-flip rings are isotropic, whereas the
perpendicular spin-flip channel retains the $3+\cos2\theta$ anisotropy.

\begin{figure}
    \centering
    \includegraphics[width=0.98\textwidth]{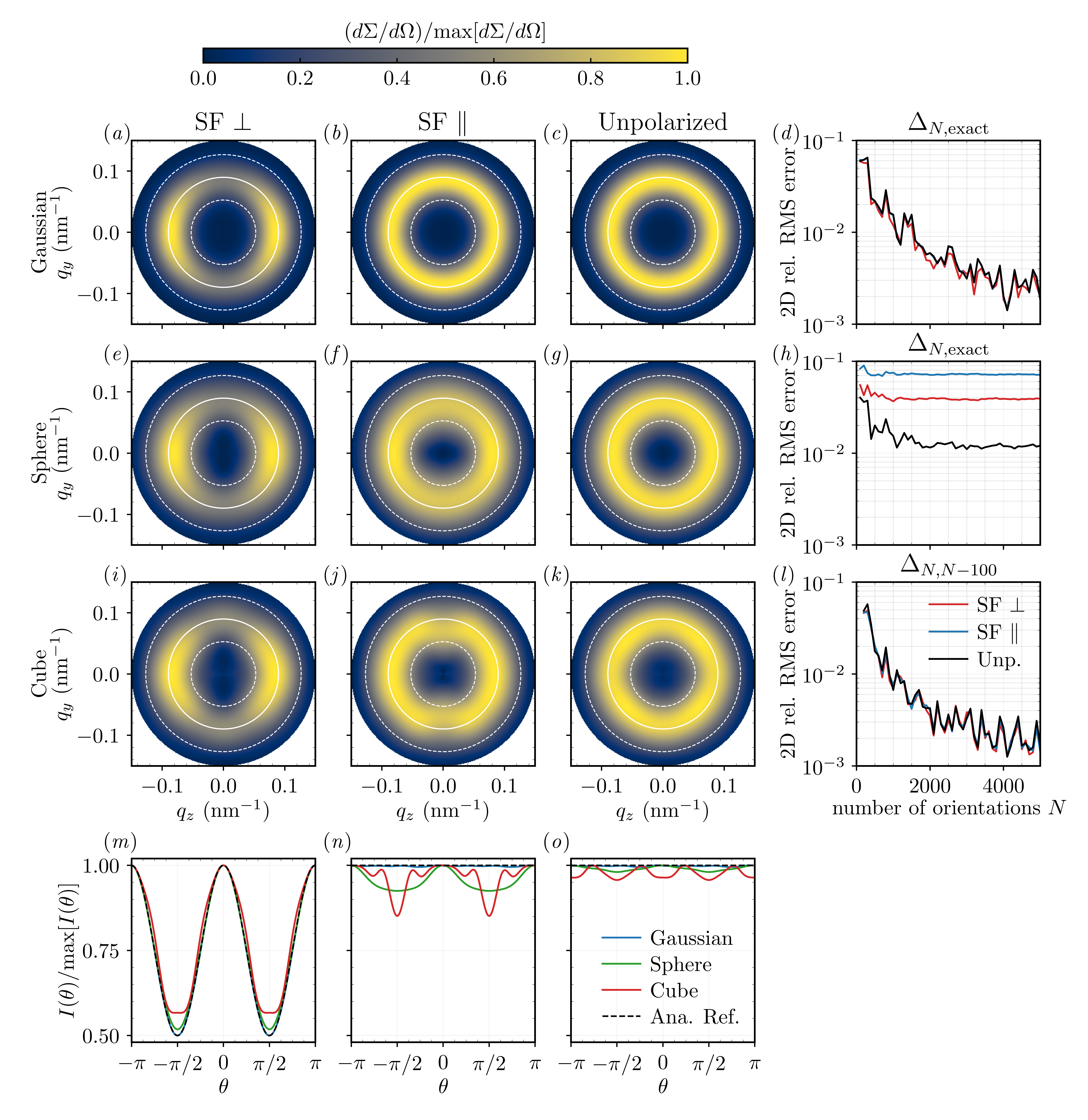}
    \caption{
    Powder-average convergence test with the transverse angle held fixed
    at $\gamma=0$. The calculation uses the same plotting and
    normalization conventions as in Fig.~\ref{fig2}, but omits the sampling
    over rotations of the transverse helix basis. The comparison is a
    diagnostic for the completeness of the orientational average rather
    than a parameter study of the embedding geometries. It demonstrates
    that a fixed transverse basis can lead to different convergence
    behavior, whereas the full powder average requires sampling the
    third Euler angle unless an additional symmetry makes this degree of
    freedom redundant.
    }
    \label{fig:gamma0_appendix}
\end{figure}

Fig.~\ref{fig:gamma0_appendix} illustrates the same point numerically.
It is not intended as an optimized comparison of different embedding
length scales. Rather, it shows that fixing $\gamma=0$ can change the
convergence behavior for otherwise plausible parameters. The effect is
small for the Gaussian example shown here, because the overlap of the two
Gaussian satellites is exponentially suppressed for the chosen
$k\sigma$. It is more visible for the spherical embedding, whose
finite-support form factor has oscillatory tails. The finite cube is
monitored by a differential convergence metric and therefore should not
be read as a direct analytical error estimate. 
The general conclusion is methodological: integration over only two Euler angles (e.g., fixing $\gamma=0$ and integrating over $\alpha$ and $\beta$) does not, in general, constitute a complete powder average. Such a reduction is justified only if the observable is invariant under rotations associated with the omitted Euler angle, as can occur for axially symmetric linear-vortex models~\cite{Adams2024vortex,Adams2026Landscape}.
%
%
In generic simulations, or
whenever this symmetry reduction is not guaranteed, the full
three-angle average should be sampled.

\section{Analytical powder average for a sphere-embedded helix}
\label{app:sphere_average}

The same calculation can be carried out for a helix embedded in a
spherical volume. The tensor part of the powder average is identical to
Appendix~\ref{app:gaussian_average}; only the scalar weight associated
with the two broadened satellites changes. For the spherical support,
\begin{align}
    \widetilde{S}_{\mathrm{S}}(\mathbf{q})
    &=
    \frac{V_{\mathrm{S}}}{(2\pi)^{3/2}}
    s(qR),
    \qquad
    s(x)=3\,\frac{j_1(x)}{x}.
\end{align}
Introducing the
dimensionless variables
\begin{align}
    u=qR,
    \qquad
    u_0=kR,
\end{align}
the corresponding dimensionless satellite arguments are
\begin{align}
    x_{\mp}
    =
    \sqrt{
        u^2+u_0^2\mp2uu_0\mu
    } .
\end{align}
Here $x_-$ and $x_+$ correspond to
$|\mathbf{q}-\mathbf{k}|R$ and $|\mathbf{q}+\mathbf{k}|R$,
respectively. Since the spherical form factor is real, the same
argument as in Appendix~\ref{app:gaussian_average} applies: the
nonchiral cross sections depend only on the real symmetric tensor
$T_{ij}$, and the mixed terms between the two transverse helix
components do not contribute. The scalar weight that replaces
$\cosh(2\eta\mu)$ in the Gaussian calculation is therefore
\begin{align}
    W_{\mathrm{S}}(\mu;u,u_0)
    =
    \frac{
        s^2(x_-)+s^2(x_+)
    }{2}.
\end{align}
The corresponding dimensionless spherical line-shape kernels are
\begin{align}
    \mathcal{K}_n(u,u_0)
    =
    \left\langle
        \mu^n W_{\mathrm{S}}(\mu;u,u_0)
    \right\rangle_{\alpha,\beta}
    =
    \frac{1}{2}
    \int_{-1}^{1}
    \mu^n
    W_{\mathrm{S}}(\mu;u,u_0)
    d\mu,
    \qquad
    n=0,2 .
    \label{eq:sphere_moments_mu}
\end{align}
As before, the second-rank tensor average is fixed by axial symmetry
about $\hat{\mathbf{q}}$: the trace gives $\mathcal{K}_0$, and the
projection along $\hat{\mathbf{q}}$ gives $\mathcal{K}_2$. Thus, the full
powder-averaged tensor has the same structure as
equation~\eqref{eq:appendix_full_average_tensor}, with
$J_n$ replaced by $\mathcal{K}_n$ and with the overall spherical
volume factor included,
\begin{align}
    \left\langle T_{ij}\right\rangle_{\alpha,\beta,\gamma}
    =
    \frac{M_{\mathrm{s}}^2}{4}
    \frac{V_{\mathrm{S}}^2}{(2\pi)^3}
    \left[
        \left(
            \mathcal{K}_0+\mathcal{K}_2
        \right)
        \delta_{ij}
        +
        \left(
            \mathcal{K}_0-3\mathcal{K}_2
        \right)
        \hat{q}_i\hat{q}_j
    \right].
    \label{eq:appendix_sphere_average_tensor}
\end{align}
Since $\widetilde{S}_{\mathrm{S}}(Q)$ is a radial function, the kernels
can also be written as one-dimensional integrals over the satellite
argument,
\begin{align}
    \mathcal{K}_n(u,u_0)
    =
    \frac{1}{2uu_0}
    \int_{|u-u_0|}^{u+u_0}
    x
    \left(
        \frac{u^2+u_0^2-x^2}{2uu_0}
    \right)^n
    s^2(x)\,dx,
    \qquad
    n=0,2 ,
    \label{eq:sphere_moments_p}
\end{align}
for $u,u_0>0$, with the limiting cases obtained by continuity.
Equation~\eqref{eq:sphere_moments_p} is an exact one-dimensional
integral representation of the orientational average for the spherical
embedding. It is less compact than the Gaussian result because the
square of the spherical form factor does not reduce to a simple
exponential in $\mu$. We combine the two
kernels into the single spherical line-shape function
\begin{align}
    \mathcal{F}_{\mathrm{S}}(u,u_0)
    =
    \mathcal{K}_0(u,u_0)
    +
    \mathcal{K}_2(u,u_0).
    \label{eq:appendix_sphere_lineshape}
\end{align}
After this reduction the three magnetic SANS cross sections are therefore fully represented by
$\mathcal{F}_{\mathrm{S}}(qR,kR)$. With the same physical prefactor $\frac{8\pi^3}{V}
    b_{\mathrm{H}}^2M_{\mathrm{s}}^2$ as in
Equations~\eqref{eq:gaussian_powder_cross_sections1}$-$\eqref{eq:gaussian_powder_cross_sections},
the full powder-averaged cross sections become
\begin{align}
    \left\langle
        \frac{d\Sigma_{\mathrm{M}}}{d\Omega}
    \right\rangle
    &=
    \frac{8\pi^3}{V}
    b_{\mathrm{H}}^2M_{\mathrm{s}}^2
    \frac{V_{\mathrm{S}}^2}{(2\pi)^3}
    \frac{\mathcal{F}_{\mathrm{S}}(qR,kR)}{2},
    \\
    \left\langle
        \frac{d\Sigma_{\mathrm{sf}}^{\parallel}}{d\Omega}
    \right\rangle
    &=
    \frac{8\pi^3}{V}
    b_{\mathrm{H}}^2M_{\mathrm{s}}^2
    \frac{V_{\mathrm{S}}^2}{(2\pi)^3}
    \frac{\mathcal{F}_{\mathrm{S}}(qR,kR)}{4},
    \\
    \left\langle
        \frac{d\Sigma_{\mathrm{sf}}^{\perp}}{d\Omega}
    \right\rangle
    &=
    \frac{8\pi^3}{V}
    b_{\mathrm{H}}^2M_{\mathrm{s}}^2
    \frac{V_{\mathrm{S}}^2}{(2\pi)^3}
    \frac{\mathcal{F}_{\mathrm{S}}(qR,kR)}{8}
    \left(
        3+\cos2\theta
    \right).
    \label{eq:sphere_powder_cross_sections}
\end{align}
Thus, the spherical embedding changes only the radial line shape through
the dimensionless function $\mathcal{F}_{\mathrm{S}}(qR,kR)$. If $kR$
is fixed, this line-shape function may be viewed as a function of $qR$
alone. The polarization-dependent angular factors are the same as for
the Gaussian embedding: the unpolarized and parallel spin-flip channels
are isotropic after the full powder average, whereas the perpendicular
spin-flip channel retains the $3+\cos2\theta$ anisotropy.

\section{Finite-cube effects and numerical powder averages}
\label{app:cube_effects}

\begin{figure}
    \centering
    \includegraphics[width=1.0\textwidth]{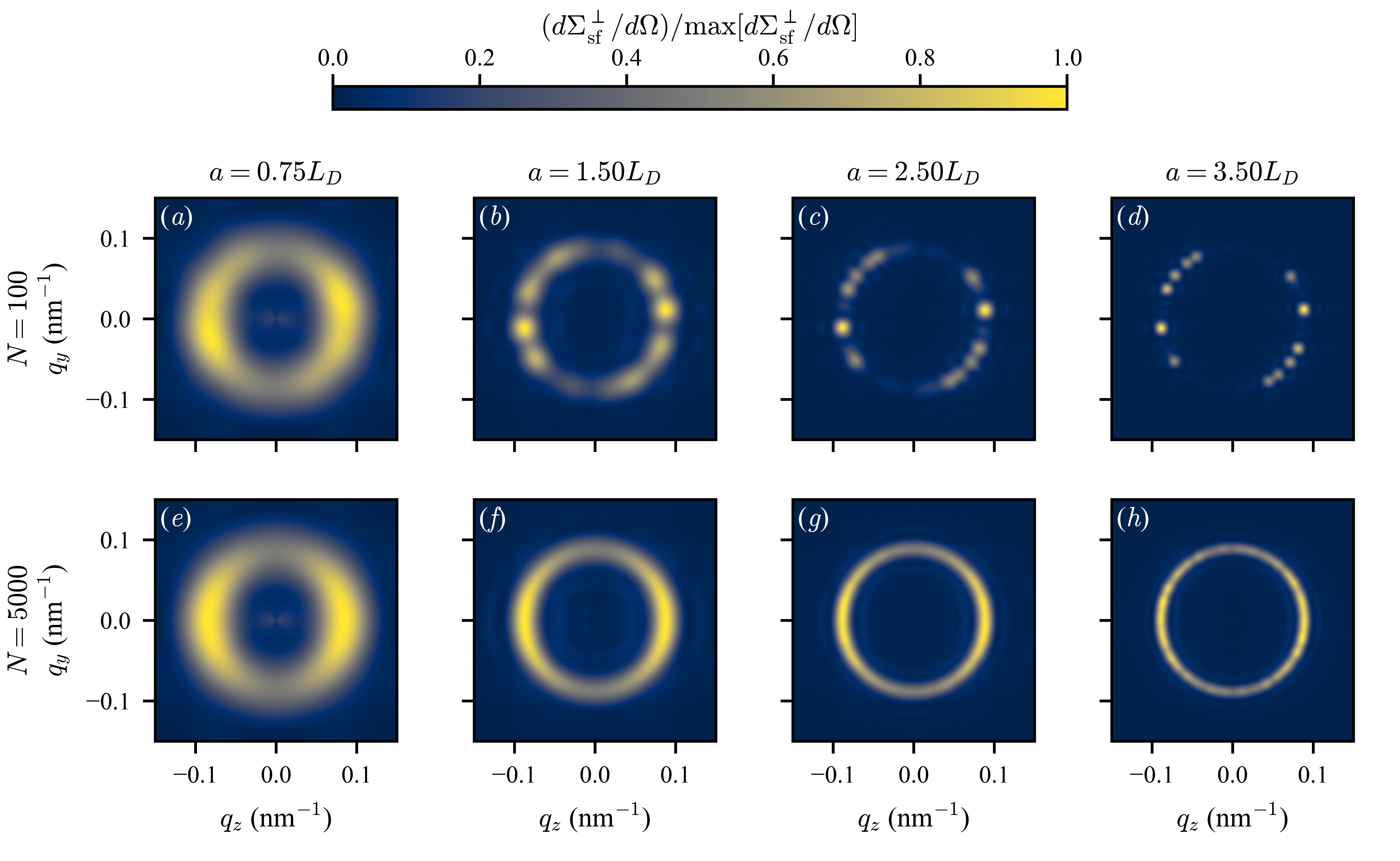}
    \caption{
    Perpendicular spin-flip powder average $d \Sigma^{\perp}_{\mathrm{sf}} / d \Omega$ for a helix embedded in a
    fixed axis-aligned cube. The cube itself is not rotated; only the
    propagation direction $\hat{\mathbf{k}}$ and the transverse helix basis are averaged.
    The detector range is restricted to
    $|q_y|,|q_z|\leq0.15\,\mathrm{nm}^{-1}$.
    The columns show different cube half-widths $a$, and the rows compare
    $N=100$ with $N=5000$ sampled helix-frame orientations. Larger cubes produce
    narrower reciprocal-space form factors and therefore more
    Bragg-like spots for small sample numbers.
    }
    \label{fig:cube_sweep}
\end{figure}

Micromagnetic simulations are necessarily performed in a finite
computational volume. In the present notation, this is represented by the
cube form factor in equation~\eqref{eq:cube_form_factor}. 
For a finite number of sampled helix-frame orientations, the cube form factor affects
the visual convergence of the powder average. Fig.~\ref{fig:cube_sweep}
shows the perpendicular spin-flip powder average for a fixed
axis-aligned cube while only the helix propagation direction and its
transverse basis are rotated. The number of orientations is either
$N=100$ or $N=5000$, and the cube half-width $a$ is varied. Increasing the
real-space cube size narrows the reciprocal-space form factor, so that
individual orientations contribute more spot-like features. With only
$N=100$ orientations, the ring can therefore look like a set of
Bragg-like spots, while $N=5000$ gives a much smoother powder ring for
the representative parameters shown here.

This is directly relevant when comparing analytical powder averages with
finite-volume simulations. The number of sampled orientations, the
commensurability of the helix with the simulation box, and the
real-space size of the simulated object all influence the apparent
smoothness of the ring. In Fig.~\ref{fig2}, the cube convergence curve
uses the same Sobol sampling of the full helix frame as the Gaussian and
spherical cases and monitors the stepwise two-dimensional RMS metric
$\Delta_{N,N-100}$ from equation~\eqref{eq:convergence_metric2}. For the
volume-matched cube with a side length of $2a=1.209L_{\mathrm{D}}$, the
$1\,\%$ stepwise-change criterion is reached in all three channels at
$N=900$ and remains below this value from $N=1200$ onward for this
sampling rule. This criterion measures incremental stability and should
not be interpreted as a $1\,\%$ absolute error relative to the
infinite-sample result. Larger
cubes require more orientations because their reciprocal-space peaks are
sharper.

\section{Unpolarized angular anisotropy landscape}
\label{app:unpolarised}

The magnetic configurations and orientational averaging procedure are identical to those discussed for the perpendicular spin-flip cross section in Section~\ref{sec:angular_anisotropy}. Therefore, we focus on the differences arising from the unpolarized magnetic SANS cross section ~\eqref{eq:perp_spinflipunpol}. The same four limiting cases are considered to identify the symmetry classes appearing in the angular-anisotropy landscape.

\begin{figure}
    \centering
    \includegraphics[width=\linewidth,height=0.80\textheight,keepaspectratio]{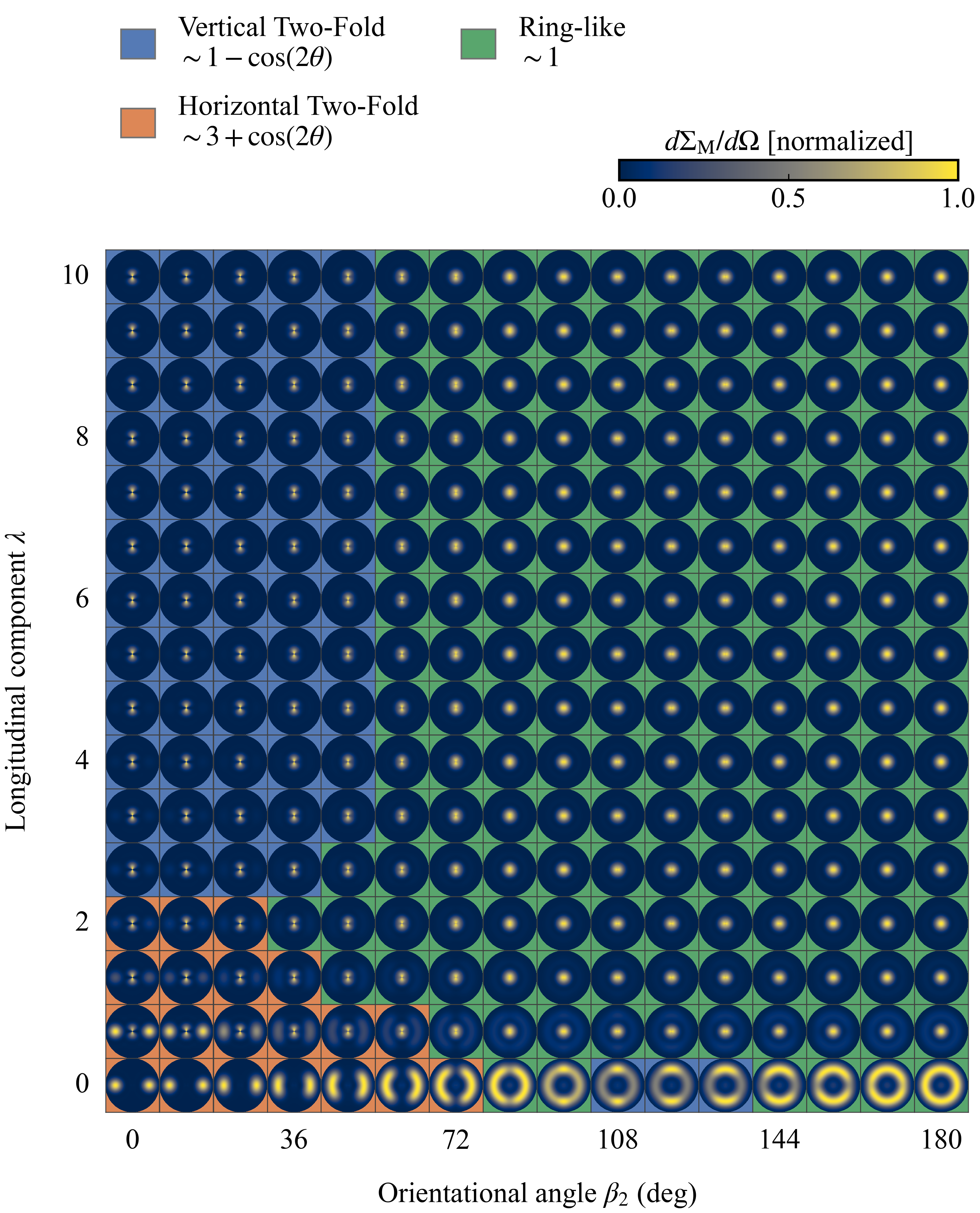}
    \caption{
    Symmetry-resolved map of the normalized two-dimensional unpolarized SANS cross section for longitudinal helical states. Columns vary the orientational cutoff $\beta_2$, and rows vary the
    longitudinal parameter $\lambda$. The background colors identify the
    reference function with the smallest root-mean-square deviation from
    the radially integrated angular profile. The horizontal direction corresponds to $q_z$ and the vertical one to $q_y$.
    }
    \label{fig7}
\end{figure}

\textbf{(i)~Coherently oriented transverse helix ($\beta_2 = 0^\circ$ and $\lambda=0$)}

The scattering consists of the two broadened helical satellites at%
\begin{equation}
\mathbf{q}=\pm\mathbf{k} ,
\end{equation}
analogous to the spin-flip case.

\textbf{(ii)~Coherently oriented, near uniform state ($\beta_2 = 0^\circ$ and $\lambda = 10$)}

The Fourier magnetization is dominated by $\widetilde{M}_z$ and the unpolarized cross section~\eqref{eq:perp_spinflipunpol} reduces to
\begin{equation}
\frac{d\Sigma_{\mathrm{M}}}{d\Omega}
\propto
|\widetilde{M}_z|^2 \sin^2\theta.
\end{equation}

The angular dependence becomes
\begin{equation}
I_{\mathrm{M}}(\theta)
\propto
1-\cos(2\theta).
\end{equation}
Thus, the nearly uniform state belongs to the vertical
twofold symmetry class.

\textbf{(iii)~Powder-averaged transverse helix ($\beta_2 = 180^\circ$ and $\lambda = 0$)}

After isotropic averaging of the propagation direction, the helical satellites are distributed over the shell %
\begin{equation}
|\mathbf{q}|\simeq k ,
\end{equation}
producing a ring as we already discussed in the spin-flip cross-section. In comparison to equation~\eqref{eq:angular_factor}, the unpolarized magnetic cross section contains no residual angular modulation.
\begin{equation}
\left\langle
\frac{d\Sigma_{\mathrm{M}}}{d\Omega}
\right\rangle
=
F(q),
\end{equation}
so that,
\begin{equation}
I_{\mathrm{M}}(\theta)\propto 1.
\end{equation}
Thus, the unpolarized powder average of the transverse helix is
azimuthally isotropic and belongs to the ringlike symmetry class.

\textbf{(iv)~Powder-averaged, nearly uniform state ($\beta_2 = 180^\circ$ and $\lambda = 10$)}

In the limit $\lambda\rightarrow\infty$, the magnetization of each configuration
becomes parallel to its local propagation direction,
\begin{equation}
\mathbf{m}(\mathbf{r})
\longrightarrow
\widehat{\mathbf{k}}.
\end{equation}
In this uniform limit, averaging over an isotropic distribution
of $\hat{\mathbf{k}}$ gives
\begin{equation}
\left\langle
|\widetilde{M}_x|^2
\right\rangle
=
\left\langle
|\widetilde{M}_y|^2
\right\rangle
=
\left\langle
|\widetilde{M}_z|^2
\right\rangle
=
\frac{|\widetilde{M}|^2}{3},
\end{equation}
while the mixed term vanishes,
\begin{equation}
\left\langle
\widetilde{M}_y\widetilde{M}_z^{*}
+
\widetilde{M}_y^{*}\widetilde{M}_z
\right\rangle
=
0.
\end{equation}
Substitution into the unpolarized cross section gives
\begin{align}
\left\langle
\frac{d\Sigma_{\mathrm{M}}}{d\Omega}
\right\rangle
&\propto
\frac{|\widetilde{M}|^2}{3}
\left[
1+\cos^2\theta+\sin^2\theta
\right]
\\
&=
\frac{2|\widetilde{M}|^2}{3}
\\
&=
I_{\mathrm{M}}(\theta) \propto 1.
\end{align}
which is independent of $\theta$. Hence, the powder-averaged nearly uniform state belongs to the ringlike symmetry class.

\bibliography{references}

\end{document}